\RequirePackage{fix-cm}
\documentclass{iopjournal}

\usepackage{amsmath,amssymb,mathrsfs}
\DeclareFontFamily{U}{rsfs}{\skewchar\font127 }
\DeclareFontShape{U}{rsfs}{m}{n}{<-6>rsfs5 <6-8.5>rsfs7 <8.5->rsfs10}{}
\graphicspath{{./}{figs/}}
\usepackage{booktabs,array}
\usepackage{amsthm}
\usepackage[numbers,sort&compress]{natbib}
\newtheorem{theorem}{Theorem}

\newcommand{\Kell}{\mathsf{K}}
\newcommand{\Eell}{\mathsf{E}}
\newcommand{\Hl}{\mathrm{Hl}}
\newcommand{\DW}{\mathcal{D}_W}
\newcommand{\Dg}{\mathcal{D}_g}
\renewcommand{\d}{\mathrm{d}}

\makeatletter
\renewcommand{\articletype}[1]{{\noindent\scriptsize\sf\bfseries\MakeUppercase{#1}}\par\vspace{2mm}}
\makeatother
\makeatletter
\AtBeginDocument{\global\@rightskip\z@skip\global\rightskip\z@skip}
\makeatother

\begin{document}

\articletype{Paper}

\title{The Hannay angle of a nonlinear spin diverges at the excited-state quantum phase transition}

\author{Chon-Fai Kam$^{1,2,*}$ and En-Jui Kuo$^{3}$}

\affil{$^1$Dipartimento di Fisica e Chimica ``Emilio Segr\`e'', Universit\`a degli Studi di Palermo, Via Archirafi 36, I-90123 Palermo, Italy}

\affil{$^2$DSIMB, Inserm, BIGR U1134, Universit\'e Paris Cit\'e and Universit\'e de La R\'eunion, 75015 Paris, France}

\affil{$^3$Department of Electrophysics, National Yang Ming Chiao Tung University, Hsinchu, Taiwan, R.O.C.}

\affil{$^*$Author to whom any correspondence should be addressed.}

\email{dubussygauss@gmail.com (C.-F. Kam), kuoenjui@nycu.edu.tw (E.-J. Kuo)}


\begin{abstract}
We show that the Hannay angle of a nonlinear spin diverges at an excited-state quantum phase transition. The Hannay angle is the shift along the orbit that the spin acquires beyond the dynamical phase when its anisotropy axes turn slowly through half a turn about the axis of the energy minimum. For the generalized top, a spin with quadratic anisotropy, it was known only for small orbits. We find that the time-averaged spin component along this rotation axis equals the precession frequency divided by its small-orbit value. With this identity the Hannay angle at every amplitude below the separatrix is fixed by how the precession frequency depends on the action. The transition is the logarithmic peak of the quantum level density at the separatrix, and there the Hannay angle diverges as $1/[\delta\ln^2(1/\delta)]$ in the distance $\delta$ in action. For a quantum spin of length $j$ the divergence becomes a finite peak, whose height grows more slowly than $j$ over three decades of $j$. In the energy the Hannay angle is a closed form in a Heun function, whose logarithmic singular point at the saddle energy is the transition. The first anharmonic correction to the Hannay angle per unit area breaks the hyperbolic geometry that underlies an earlier de Sitter description of the parameter space. With the identity the Hannay angle of a biaxial macrospin can be read from its nonlinear frequency shift without turning the axes.
\end{abstract}

\section{Introduction}

An excited-state quantum phase transition (ESQPT) is a nonanalytic feature of the excited spectrum at a critical energy \cite{caprio2008,stransky2014,cejnar2021}. In collective spin models such as the Lipkin--Meshkov--Glick (LMG) model it is a logarithmic peak of the level density at the energy of the classical separatrix, the orbit through the saddle points of the energy. An ESQPT phase diagram has been mapped in an atomic ferromagnetic quantum gas \cite{meyerhoppe2023}. Yuan and coworkers found numerically that the derivative of the excited-state Berry phases of the LMG model with respect to the coupling becomes singular at the ESQPT \cite{yuan2012,yuan2015}. The Hannay angle, the classical counterpart of a Berry phase, is the semiclassical limit of its action derivative \cite{berry1984,berry1985}. For collective spins it has been evaluated only for small oscillations, far from the separatrix \cite{kam2017,kam2025,ruckriegel2020}. The same holds for interacting two-mode boson systems \cite{wu2005,liufu2010,li2011}. We show that the Hannay angle diverges at the ESQPT.

We study a spin with quadratic anisotropy, the generalized top of Ref.~\cite{kam2017}. It is the classical limit of the LMG model without a transverse field \cite{lipkin1965,ribeiro2008}, and a biaxial macrospin without applied field has the same Hamiltonian \cite{bertotti2009}. The polarization of light in a nonlinear optical fiber is predicted to follow the orbits and the separatrix of a generalized LMG model \cite{kam2026optcom}. When the principal axes of the anisotropy turn slowly by $\pi$ about the axis of the energy minimum, the spin returns to its orbit. Its position along the orbit then differs from the value accumulated at the precession frequency by the Hannay angle \cite{hannay1985,montgomery1988}.

For loops that rotate the Hamiltonian a general formula gives the Hannay angle at every amplitude \cite{golin1989,marsden1990,berrymorgan1996,siburg2026}. With $S_y$ the spin component along the rotation axis, the formula fixes the angle through the action derivative of the orbit average $\langle S_y\rangle$ \cite{golinmarmi1989,berrymorgan1996}. Berry and Morgan evaluated it in complete elliptic integrals for the rotating orbits of a slowly turned pendulum potential \cite{berrymorgan1996}. Their orbits lie above the separatrix, and they did not examine the limit in which the orbits approach it. To our knowledge no Hannay angle has been followed to a separatrix. We show that $\langle S_y\rangle=\nu/\omega$ for every orbit below the separatrix, where $\nu$ is the precession frequency and $\omega$ the linear frequency of small oscillations. In the rescaled time $\tau$ defined by $\d\tau=S_y\,\d t$ the projection of the orbit onto the $(S_x,S_z)$ plane is a harmonic oscillation at the frequency $\omega$. One orbit thus lasts $2\pi/\omega$ in $\tau$ and $2\pi/\nu$ in $t$, and the ratio of the two durations is $\langle S_y\rangle$ [Eq.~(\ref{eq:Sy})]. Inserted into the general formula, this identity fixes the Hannay angle through the anharmonicity $E''(I)=\d\nu/\d I$, the dependence of the precession frequency on the action $I$ [Eq.~(\ref{eq:DT})].

We find that the Hannay angle diverges as $1/[\delta\ln^2(1/\delta)]$ at a distance $\delta$ in action from the separatrix. This divergence is the classical signature of the ESQPT, because the anharmonicity is set by the level density and its slope in energy [Eq.~(\ref{eq:main})]. For a spin of length $j$ the divergence becomes a finite peak. Exact diagonalization at a fixed anisotropy from $j=200$ to $204800$ shows that the peak height grows more slowly than $j$.

As a function of the energy the precession period is a Heun function, whose singular points are the energies of the minimum, the saddles and the maximum [Eqs.~(\ref{eq:heunstd}) and (\ref{eq:heun})]. The Hannay angle is thus an explicit expression in this function and its derivative. The loop conserves the action, so the natural variable of the Hannay angle is the action. Theorem~\ref{thm:nonhol} shows that $E(I)$ satisfies no linear differential equation with polynomial coefficients, that is, $E(I)$ is not D-finite \cite{stanley1980}. By Eq.~(\ref{eq:DT}) the Hannay angle is not D-finite either. The obstruction is the logarithmic slowing of the motion at the separatrix, the same feature that produces the ESQPT. It is not special to the top. Whenever the period diverges at a separatrix as $A\ln(1/s)+B$ with analytic $A$ and $B$, the energy is not a D-finite function of the action (Theorem~\ref{thm:general}). The energy satisfies a nonlinear third-order equation in the action [Eq.~(\ref{eq:ode3})].

The Hannay 2-form gives the Hannay angle per unit area enclosed by the loop in parameter space. In the linear theory of small oscillations it is half the area form of a unit hyperbolic plane \cite{kam2017}. Reference~\cite{kam2017} reads the parameter space as a de Sitter universe with such planes as spatial slices. The classical metric is the analog of the quantum metric tensor for the tori of an integrable system \cite{gonzalez2019}, and for the LMG model in the harmonic approximation it has constant negative curvature \cite{gonzalez2021}. For small orbits we find that it equals $I^2/8$ times the same hyperbolic metric (Section~\ref{sec:three}), so its curvature form is proportional to the Hannay 2-form. At first order in the action both forms acquire corrections that vary over the hyperbolic plane, and the correction to the Hannay 2-form is three times larger. The anharmonicity thus breaks their proportionality and the hyperbolic geometry, and the de Sitter reading holds only for small orbits. At finite amplitude the Hannay 2-form is also a closed form in the Heun function [Eq.~(\ref{eq:DWclosed})].

An orbit of fixed action $I$ ceases to exist at a finite anisotropy, where the separatrix action falls below $I$. The energy minimum stays stable there. The linear theory has its stability boundary at infinite anisotropy, where the linear frequency vanishes and the linear Hannay angle diverges. Near this second boundary the Hannay angle obtained from the Berry phases of a spin $j$ has maxima that grow linearly in $j$ and are distinct from the peak at the ESQPT. With the identity the Hannay angle of a weakly damped biaxial macrospin in zero field can be read from its nonlinear frequency shift without turning the axes (Section~\ref{sec:exp}).

\section{The spin model and the adiabatic loop}
\label{sec:model}

Spin coherent states \cite{zhang1990,kam2023book} give the classical limit of the LMG model with quadratic anisotropy. This limit is the unit spin vector $\mathbf S=(S_x,S_y,S_z)$ with the Poisson brackets $\{S_x,S_y\}=S_z$ and their cyclic permutations. Its Hamiltonian is
\begin{equation}
H=\tfrac12\left(\alpha S_x^2+2\beta S_xS_z+\gamma S_z^2\right).
\label{eq:H}
\end{equation}
Following Ref.~\cite{kam2017} we call Eq.~(\ref{eq:H}) the generalized top. It is the free asymmetric top on the sphere of fixed angular momentum, with one principal moment of inertia infinite \cite{opatrny2018}. The Hannay angle we study comes from a slow change of the parameters. It is distinct from the Montgomery phase, the geometric rotation angle of the free top at fixed parameters \cite{montgomery1991,levi1993,natario2010,mecholsky2019}, and from the Hannay angle that the slow precession of a heavy top imparts to its fast spin \cite{berryshukla2011}.

The loop below changes the anisotropy of the quadratic form at fixed trace, so we separate the trace from the anisotropy. We write $\alpha=T+X$, $\gamma=T-X$ and $\beta=Y$, so that $T$ is half the trace and $(X,Y)$ measures the anisotropy with magnitude $R=\sqrt{X^2+Y^2}$. The principal values of the quadratic form are $a=T+R$ and $b=T-R$. In the principal frame, with $S_x$ along the axis of $a$, the Hamiltonian is $H=\tfrac12(aS_x^2+bS_z^2)$. We take $a>b>0$, so that the poles $\pm S_y$ are energy minima. Small oscillations about them have the linear frequency $\omega=\sqrt{ab}=\sqrt{\alpha\gamma-\beta^2}$. We measure the anisotropy by the ratio $\kappa=a/b>1$ and parametrize it by a rapidity $\psi\ge0$ with $\kappa=e^{2\psi}$, so that $T=\omega\cosh\psi$ and $R=\omega\sinh\psi$. The linear frequency vanishes on the cone $R=T$, which we call the linear cone. It bounds the region $R<T$ in which these small oscillations are stable.

\begin{figure}[t]
\centering
\includegraphics[width=15cm]{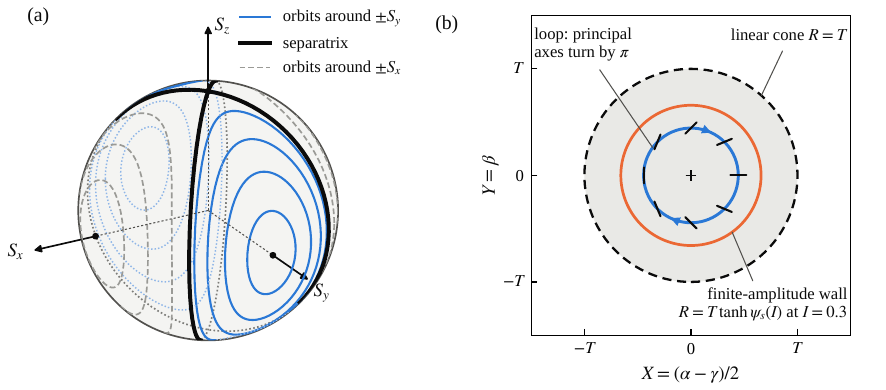}
\caption{The generalized top librates about $\pm S_y$ (a), and the adiabatic loop turns its principal axes by $\pi$ (b). (a) Energy surfaces of Eq.~(\ref{eq:H}) on the unit sphere for $\kappa=a/b=2.6$ in the principal frame. Thin solid curves are librations about $\pm S_y$. They are bounded by the separatrix (thick), the great circles through the saddles $\pm S_z$. Dashed curves circulate about $\pm S_x$ on the near side of the sphere. Dotted curves lie on the far side of the sphere. (b) Parameter plane $(X,Y)$ at fixed $T$. The disk $R<T$ is the stable region of the linear theory. Its boundary is the linear cone $R=T$, on which the linear frequency $\omega$ vanishes. A torus of action $I$ exists only inside a smaller disk, shown for $I=0.3$. Its radius $T\tanh\psi_s(I)$ follows from the separatrix action of Eq.~(\ref{eq:Is}) and is given in Eq.~(\ref{eq:wall}). The loop is drawn for $\kappa=2.6$. Black bars give the direction of the principal axis of $a$ along the loop. They are drawn as seen from $-S_y$ with $S_x$ to the right and $S_z$ up. The cross marks the isotropic point $R=0$. The loop is traversed clockwise, which turns the principal axes by $+\pi$ about $+S_y$. A counterclockwise loop reverses the sign of the Hannay angle.}
\label{fig:model}
\end{figure}

Librations about $\pm S_y$ are bounded by a separatrix [Fig.~\ref{fig:model}(a)], the pair of great circles $S_y=\pm\sqrt{\kappa-1}\,S_x$. These pass through the saddle points $\pm S_z$ at the energy $E_s=b/2$. The action of an orbit around $+S_y$ is the enclosed area divided by $2\pi$. The separatrix around $+S_y$ bounds a spherical lune with vertices $\pm S_z$ and opening angle $\pi-2\arccos(1/\sqrt\kappa)$, and its area on the unit sphere is twice this angle. The action thus grows from $I=0$ at the minimum to the separatrix value
\begin{equation}
I_s=1-\frac{2}{\pi}\arccos\frac{1}{\sqrt\kappa}.
\label{eq:Is}
\end{equation}
The angle variable $\Theta$ advances uniformly in time along each orbit, and the area element of the sphere is $\d I\,\d\Theta$. For the isotropic top with $a=b$ the orbits are circles about the $S_y$ axis, $I=1-S_y$ and $\Theta$ is the azimuth. A spin $j$ has $j+\tfrac12$ quantum states per unit of this action, so its librating levels sit at the actions $I_n=(n+\tfrac12)/(j+\tfrac12)$ with $n=0,1,2,\dots$. A rotation by $\pi$ about a principal axis in the $(S_x,S_z)$ plane maps the well at $+S_y$ onto the well at $-S_y$. Each action $I_n$ thus carries a doublet of nearly degenerate states split by tunneling between the wells, and their combinations are localized near $\pm S_y$.

The loop turns the principal axes of the anisotropy by $\pi$ about the $S_y$ axis while the principal values stay fixed. It keeps $T$ and $R$ fixed and moves $(X,Y)=R(\cos2\varphi,-\sin2\varphi)$ once around the origin as $\varphi$ runs from $0$ to $\pi$ [Fig.~\ref{fig:model}(b)]. The Hamiltonian and each of its orbits return to themselves because a quadratic form is invariant under a rotation by $\pi$ about a principal axis. Each orbit is an invariant torus of this system with one degree of freedom, and we use both words. The Hannay angle $\Delta\Theta(I)$ is the shift of $\Theta$ beyond the dynamical phase $\int\nu\,\d t$, where $\nu=\d E/\d I$ is the precession frequency. We call the libration about $+S_y$ the precession of the spin. The loop is adiabatic when the axes turn slowly compared with this frequency.

We call the harmonic approximation of small oscillations about $\pm S_y$ the linear theory. In it the Hannay angle is half the area that the loop encloses in the unit hyperbolic plane with radial coordinate $\psi$. For small orbits the spin is a generalized harmonic oscillator of frequency $\omega$, whose Hannay angle is known \cite{hannay1985,berry1985}, and for the present loop $\Delta\Theta=\pi(\cosh\psi-1)$ \cite{kam2017,kam2025}. The Hannay connection gives the shift of the angle variable for each small step of the parameters. Its curvature is the Hannay 2-form $W$, which gives the shift per unit enclosed area. In the linear theory $W=\tfrac12\sinh\psi\,\d\psi\wedge\d(2\varphi)$, half the area form of the unit hyperbolic plane. That plane is the hyperboloid $\omega=\mathrm{const}$ scaled to unit radius. The hyperboloid lies in the Minkowski space $(T,X,Y)$ with the metric $\d T^2-\d X^2-\d Y^2$, since $\omega^2=T^2-X^2-Y^2$.

\section{Hannay angle at finite amplitude}
\label{sec:exact}

The general formula \cite{golin1989,golinmarmi1989,berrymorgan1996} applies to a loop generated by rotations about a fixed axis. It averages the spin component along that axis over the orbit and gives the Hannay angle through the action derivative of this average. Our loop turns the principal axes about the $S_y$ axis, so we need the orbit average of $S_y$ at finite amplitude. We show that this average equals $\nu/\omega$, the precession frequency in units of the linear frequency. In the principal frame an orbit of energy $E$ reads $S_x=\sqrt{2E/a}\cos\chi$ and $S_z=\sqrt{2E/b}\sin\chi$. The equations of motion $\dot S_i=\{S_i,H\}$ reduce to
\begin{equation}
\dot\chi=\omega S_y .
\label{eq:chidot}
\end{equation}
The angle $\chi$ thus advances at the constant rate $\omega$ in the time variable $\tau$ defined by $\d\tau=S_y\,\d t$. In $\tau$ the projection of the orbit onto the $(S_x,S_z)$ plane is a harmonic oscillation.
One period corresponds to $\Delta\chi=2\pi$, so the orbit average of $S_y$ is
\begin{equation}
\langle S_y\rangle=\frac{\nu}{\omega}
\label{eq:Sy}
\end{equation}
for every orbit below the separatrix. For a Hamiltonian $H(S_x,S_z)$ beyond quadratic order the same change of time gives $\langle S_y\rangle=\nu/\nu_p$, where $\nu_p$ is the frequency of the same function $H$ on the plane (Section~\ref{sec:exp}).

Inserted into the general formula, Eq.~(\ref{eq:Sy}) makes the Hannay angle a linear function of the anharmonicity $E''(I)=\d\nu/\d I$. The Hannay angle of our loop has two parts, and the general formula gives the first. This part is seen in the rotating frame, which turns with the principal axes. There the Hamiltonian keeps its form and gains the term $-\dot\varphi S_y$, which acts as a weak field along the rotation axis. To first order this field changes the energy of the orbit of action $I$ by $-\dot\varphi\langle S_y\rangle$. The frequency is the action derivative of the energy, so the field shifts it by $-\dot\varphi\,\partial_I\langle S_y\rangle$. This shift is proportional to the turning rate, and the loop lasts a time inversely proportional to it. The phase accumulated from the shift is thus $-\pi\,\partial_I\langle S_y\rangle$ at every rate, and it remains when the axes turn infinitely slowly. The second part comes from the rotation by $\pi$ at the end of the loop. This rotation maps each torus onto itself with a shift of half a period and adds $-\pi$ (Appendix~\ref{app:loop}). With Eq.~(\ref{eq:Sy}) the two parts add up to
\begin{equation}
\Delta\Theta(I)=-\pi\left(1+\frac{E''(I)}{\omega}\right).
\label{eq:DT}
\end{equation}
Equation~(\ref{eq:DT}) expresses a geometric phase through a property of the top at fixed parameters. The derivative compares orbits of neighboring action, so the Hannay angle measures the anharmonicity of the precession, the slope of its frequency against the action. For a spin $j$ the actions are discrete, and the derivative becomes the difference between neighboring doublets [Eq.~(\ref{eq:DTq})].

We compute the anharmonicity from the precession frequency as a function of energy, since $\partial_I=\nu\,\partial_E$ turns each action derivative into an energy derivative. With the classical level density per unit energy $\rho(E)=\d I/\d E=1/\nu$ we have $E''(I)=-\rho'(E)/\rho(E)^3$ and
\begin{equation}
\Delta\Theta=-\pi+\frac{\pi}{\omega}\,\frac{\rho'(E)}{\rho(E)^{3}} .
\label{eq:main}
\end{equation}
A spin $j$ has $(j+\tfrac12)\rho$ quantum states per unit energy, so Eq.~(\ref{eq:main}) expresses the Hannay angle through the quantum level density and its slope.

\begin{figure}[t]
\centering
\includegraphics[width=15cm]{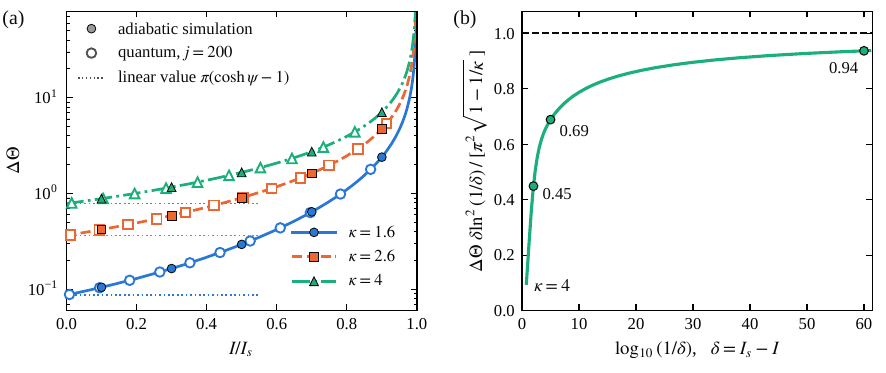}
\caption{Equation~(\ref{eq:main}) agrees with the classical and quantum calculations at finite amplitude (a) and approaches its separatrix asymptote logarithmically slowly (b). Angles are in radians. (a) $\Delta\Theta$ against $I/I_s$ for $\kappa=1.6$, 2.6 and 4. Lines show Eq.~(\ref{eq:main}), and dotted lines mark the linear value $\pi(\cosh\psi-1)$. Filled markers show the adiabatic simulation of the classical motion with $b=1$. It is run at the mean angular velocities $\Omega=4\times10^{-3}$, $2\times10^{-3}$ and $10^{-3}$ of the turning axes and extrapolated to zero loop rate. The simulation fixes $\Delta\Theta$ modulo $2\pi$, and the branch nearest the prediction is shown. Open markers show the quantum Hannay angle of Eq.~(\ref{eq:DTq}) for $j=200$ at $I=(n+1)/(j+\tfrac12)$, built from the Berry phases of neighboring doublets. They are drawn for evenly spaced pairs with $I<0.93\,I_s$. For $I<0.8\,I_s$ they agree with the lines to a relative accuracy better than $2.1\times10^{-3}$. The pairs nearest the separatrix are analyzed for $\kappa=4$ in Fig.~\ref{fig:esqpt}. (b) Ratio of the exact $\Delta\Theta$ to the asymptote of Eq.~(\ref{eq:sep}) against the distance $\delta=I_s-I$ from the separatrix for $\kappa=4$. Markers give the ratio at $\delta=10^{-2}$, $10^{-5}$ and $10^{-60}$. The dashed line marks the limit 1.}
\label{fig:exact}
\end{figure}

We confirm Eq.~(\ref{eq:main}) by two independent calculations [Fig.~\ref{fig:exact}(a)]. In the classical calculation we integrate the equations of motion while the principal axes turn with a smooth ramp. The loop rate $\Omega=\pi/t_{\rm loop}$ is their mean angular velocity, with $t_{\rm loop}$ the loop duration. For $\kappa=2.6$ and $b=1$ at $I=0.5\,I_s$ the rates $\Omega=4\times10^{-3}$, $2\times10^{-3}$ and $10^{-3}$ give geometric shifts of 0.89552, 0.89942 and 0.90139. The shift converges linearly in $\Omega$, and we extrapolate it to 0.90334 at $\Omega=0$ in agreement with the prediction 0.90337.

In the quantum calculation for spin $j$ the librating states form doublets $|n,\pm\rangle$ localized near $\pm S_y$, and the loop acts on each doublet as a multiple of the identity. The Berry phase of $|n,+\rangle$ over the loop is $\pi\langle J_y\rangle_n$, where $\langle J_y\rangle_n$ is the expectation value of the spin-$j$ operator $J_y$ in that state. The Hannay angle is the semiclassical limit of the action derivative of the Berry phase, so the Berry phases of neighboring doublets define the quantum Hannay angle \cite{berry1985,li2011}
\begin{equation}
\Delta\Theta_q(n)=-\pi-\pi\left(\langle J_y\rangle_{n+1}-\langle J_y\rangle_n\right),
\label{eq:DTq}
\end{equation}
where $\mathbf J=(J_x,J_y,J_z)$ are the spin-$j$ angular-momentum operators with $\mathbf S=\mathbf J/j$ (Appendix~\ref{app:quantum}). At leading order in $1/j$ the second term of Eq.~(\ref{eq:DTq}) is the loop term $-\pi\,\partial_I\langle S_y\rangle$ with the action derivative replaced by a difference over one quantum of action. The first term $-\pi$ comes from the sign of the loop operator on the doublet, which alternates with $n$ (Appendix~\ref{app:quantum}). For $j=200$ and $\kappa=2.6$ we evaluate Eq.~(\ref{eq:DTq}) at the midpoint action $I=(n+1)/(j+\tfrac12)$. It agrees with Eq.~(\ref{eq:main}) to a relative accuracy better than $1.5\times10^{-3}$ for $I<0.8\,I_s$. The deviation decreases as $1/j^2$.

Equation~(\ref{eq:main}) is explicit because the level density $\rho=1/\nu$ equals the period of the free top divided by $2\pi$. It is thus a complete elliptic integral of the energy (Appendix~\ref{app:heun}). We write $\rho=v/\omega$ with the dimensionless energy $y=2E/b\in(0,1)$. The function $v$ is the precession period in units of the small-oscillation period $2\pi/\omega$. It equals 1 at the bottom of the well and diverges at the separatrix. As a function of $y$ it satisfies the Heun equation in its standard form \cite{ronveaux1995,dlmf31}
\begin{equation}
v''+\left(\frac1y+\frac1{y-1}+\frac1{y-\kappa}\right)v'+\frac{3y-1-\kappa}{4y(y-1)(y-\kappa)}\,v=0 .
\label{eq:heunstd}
\end{equation}
Its singular points $y=0$, $1$ and $\kappa$ are the energies of the minimum, the saddles and the maximum of $H$ on the sphere. The exponents are $(0,0)$ at each finite singular point and $(\tfrac12,\tfrac32)$ at infinity, and the accessory parameter is $(1+\kappa)/4$. The solution with $v(0)=1$ is the local Heun function of Ref.~\cite{dlmf31}
\begin{equation}
v=\Hl\!\left(\kappa,\tfrac{1+\kappa}{4};\tfrac12,\tfrac32;1,1;y\right).
\label{eq:heun}
\end{equation}
In these variables Eq.~(\ref{eq:main}) reads
\begin{equation}
\Delta\Theta=-\pi+2\pi\sqrt\kappa\,\frac{v'(y)}{v(y)^{3}} .
\label{eq:DTheun}
\end{equation}
The Hannay angle of every orbit below the separatrix is thus a closed form in one Heun function and its derivative, and Appendix~\ref{app:heun} gives the Hannay 2-form in the same way [Eq.~(\ref{eq:DWclosed})].

At the bottom of the well, where $v'(0)=(1+\kappa)/(4\kappa)$, we recover from Eq.~(\ref{eq:main}) the linear result $\Delta\Theta=\pi(\cosh\psi-1)$. In Eq.~(\ref{eq:DT}) this result is the first anharmonic coefficient of the energy, $E''(0)=-\omega\cosh\psi$. The isotropic top with $\kappa=1$ has circular orbits and $v=(1-y)^{-1/2}$, so its Hannay angle vanishes at every amplitude. The Hannay angle is thus an effect of the anisotropy alone, and Eq.~(\ref{eq:DTheun}) extends the small-orbit result of Ref.~\cite{kam2017} to every amplitude below the separatrix.

The Heun form holds in the energy and has no counterpart in the action. Equation~(\ref{eq:DT}) needs $E''(I)$, and $E(I)$ is the inverse function of the action $I(y)=\int_0^yu\,\d\tilde y$ with $u=v/(2\sqrt\kappa)$. The function $E(I)$ is real-analytic and increasing on $(0,I_s)$, so the action-angle description holds for every orbit below the separatrix. Theorem~\ref{thm:nonhol} concerns its form, not its existence. A function is D-finite if it satisfies a linear differential equation with polynomial coefficients \cite{stanley1980}, as $I(y)$ does by Eq.~(\ref{eq:heunstd}). The inverse of a D-finite function need not be D-finite (Table~\ref{tab:dfinite}). We prove the following theorem in the Supplementary Material and outline the proof in Appendix~\ref{app:nonhol}.
\begin{theorem}
For every $\kappa>1$ the energy $E(I)$ of the generalized top is not D-finite on any open interval of actions in $(0,I_s)$. In particular $E(I)$ cannot be written as a finite sum of algebraic functions multiplied by solutions of the Heun, hypergeometric or generalized hypergeometric equations with algebraic arguments.
\label{thm:nonhol}
\end{theorem}
The Hannay angle is not D-finite either. If it were, $E''(I)$ would be D-finite by Eq.~(\ref{eq:DT}), and an operator $L$ with $LE''=0$ would give $(L\,\d^2/\d I^2)E=0$ against Theorem~\ref{thm:nonhol}. The proof uses only the logarithm of the period, so it gives a statement that is not special to the top.
\begin{theorem}
Let $s>0$ be a coordinate on a family of orbits that vanishes at the separatrix, let $E=f(s)$ be the energy and $\delta(s)$ the distance in action from the separatrix. Suppose that $\d\delta/\d s=A(s)\ln(1/s)+B(s)$ with $A(0)>0$. Suppose also that $A$, $B$ and $f$ are real-analytic on an interval $(-s_0,s_0)$ and that $f$ is not constant. Then the energy is not a D-finite function of the action on any open interval of actions sufficiently close to the separatrix.
\label{thm:general}
\end{theorem}
With $s=E_s-E$ the derivative $\d\delta/\d s$ is the period divided by $2\pi$, so Theorem~\ref{thm:general} covers every separatrix at which the period diverges logarithmically with analytic coefficients. For a real-analytic Hamiltonian with one degree of freedom the period has this form at every compact separatrix whose equilibria are nondegenerate saddles (Supplementary Material). The orbit passes each saddle in a time proportional to $\ln(1/s)$ with an analytic coefficient, and the motion between the saddles takes a time analytic in $s$. Published proofs cover the Hamiltonians $p^2+G(q)$ with an analytic periodic Morse potential whose critical values are distinct \cite{biasco2023}, the orbits outside a figure-eight separatrix \cite{neishtadt2025} and the Euler top \cite{papadopoulos2013}. The top satisfies the hypothesis with $s=1-m$ (Appendix~\ref{app:nonhol}), and Theorem~\ref{thm:nonhol} follows by analytic continuation in the action. The simple pendulum is a second example (Supplementary Material). With constant $A$ and $B$ the inversion gives $s$ as $\delta$ divided by a Lambert $W$ function of $\delta$ \cite{caprio2008}, and $W$ is not D-finite \cite{flajolet2005}. The logarithm of the period is the logarithmic peak of the level density, so in these systems the ESQPT and the absence of a linear equation for $E(I)$ have the same origin. At every such separatrix the anharmonicity diverges as $|E''(I)|\simeq2\pi/[t_s\,\delta\ln^2(1/\delta)]$, where the time $t_s$ is the sum of the inverse Lyapunov exponents of the saddles that the orbit passes in one period (Supplementary Material). For the top the anharmonicity gives the Hannay angle [Eq.~(\ref{eq:DT})], so the same logarithm makes the Hannay angle diverge (Section~\ref{sec:sep}).

Although $E(I)$ satisfies no linear differential equation with polynomial coefficients, it satisfies a nonlinear one. With $y'=\d y/\d I=1/u$ the Heun equation~(\ref{eq:heunstd}) becomes the nonlinear third-order equation
\begin{equation}
p(y)\left(3y''^2-y'y'''\right)-p'(y)\,y'^2y''+\tfrac18\,p''(y)\,y'^4=0
\label{eq:ode3}
\end{equation}
for $y(I)$. Here primes on $y$ denote derivatives with respect to $I$, and primes on $p(y)=y(y-1)(y-\kappa)$ denote derivatives with respect to $y$. Equation~(\ref{eq:ode3}) and $\Delta\Theta=-\pi[1+b\,y''(I)/(2\omega)]$ express the Hannay angle through a solution of a single autonomous equation in the action.

The zeros of $p$ are the energies of the minimum, the saddles and the maximum, so Eq.~(\ref{eq:ode3}) is singular at the same energies as the Heun equation. In the energy the separatrix is the fixed singular point $y=1$. In the action it is reached at $I_s$, a value that the equation does not fix. Equation~(\ref{eq:ode3}) is invariant under shifts and rescalings of $I$, so the action at which a solution reaches $y=1$ depends on its initial data. There $1-y$ behaves as $\delta/\ln(1/\delta)$, and this singularity is the obstruction behind Theorem~\ref{thm:nonhol} (Appendix~\ref{app:nonhol}). The bottom of the well is a singular point as well, so a numerical solution takes its initial data from the series of Eq.~(\ref{eq:Eseries}) at a small action. For $\kappa=2.6$ a solution started at $I=10^{-3}$ reproduces $y(I)$ to a relative accuracy better than $5\times10^{-9}$ at $I/I_s=0.5$, 0.9 and 0.99.

\section{The separatrix and the excited-state quantum phase transition}
\label{sec:sep}

The Hannay angle diverges at the separatrix as $1/[\delta\ln^2(1/\delta)]$, where $\delta=I_s-I$ is the distance in action from the separatrix. The ESQPT is the logarithmic peak of the quantum level density $(j+\tfrac12)\rho$ at $E_s$. Equation~(\ref{eq:main}) is built from $\rho$ and its slope, so this divergence is the signature of the ESQPT in the Hannay angle. As $E$ approaches the separatrix the orbit spends a time of order $\ln[\omega/(E_s-E)]$ near each saddle. The level density $\rho$ diverges logarithmically and its derivative as $1/(E_s-E)$. The anharmonicity $E''(I)=-\rho'/\rho^3$ thus diverges, and with it Eq.~(\ref{eq:main}). In terms of the action we obtain the leading behavior
\begin{equation}
\Delta\Theta\simeq\frac{\pi^2\sqrt{1-1/\kappa}}{\delta\,\ln^2(1/\delta)},\qquad \delta=I_s-I\to0^+ .
\label{eq:sep}
\end{equation}
In terms of the energy it is $\Delta\Theta\simeq\pi^3\omega(1-1/\kappa)/[(E_s-E)\ln^3(\omega/(E_s-E))]$. Both forms follow from the expansion of the period near the separatrix (Appendix~\ref{app:sep}). The approach to the asymptote is logarithmically slow [Fig.~\ref{fig:exact}(b)], because the relative correction to Eq.~(\ref{eq:sep}) is of order $\ln\ln(1/\delta)/\ln(1/\delta)$ (Appendix~\ref{app:sep}). For $\kappa=4$ the ratio of the exact value to Eq.~(\ref{eq:sep}) is 0.45 at $\delta=10^{-2}$ and 0.94 at $\delta=10^{-60}$. A fit to numerical data at moderate $\delta$ would thus not recover the prefactor of Eq.~(\ref{eq:sep}).

A loop at the rate $\Omega$ cuts the divergence off at a distance $\delta\sim\Omega/\omega$ from the separatrix. In the rotating frame the loop adds the term $-\dot\varphi S_y$, which acts as a field along the rotation axis. To first order a field $h_yS_y$ leaves the separatrix energy unchanged, because $S_y=0$ at the saddles. It moves the separatrix in action instead, since the action at fixed energy changes by $\partial_{h_y}I=-(2\pi)^{-1}\oint S_y\,\d t$. Along the separatrix $\d t=\d\chi/(\omega S_y)$ by Eq.~(\ref{eq:chidot}), and $\chi$ advances by $2\pi$, so
\begin{equation}
\frac{\partial I_s}{\partial h_y}=-\frac{1}{\omega}.
\label{eq:Ish}
\end{equation}
We confirm Eq.~(\ref{eq:Ish}) for $\kappa=2.6$ and 4 by a numerical calculation of the enclosed area (Appendix~\ref{app:sep}). By Eq.~(\ref{eq:Ish}) the loop shifts the separatrix by $\Omega/\omega$ in action, so the adiabatic result Eq.~(\ref{eq:main}) holds only for $\delta\gg\Omega/\omega$. The asymptote of Eq.~(\ref{eq:sep}) also needs $\delta\ll1$ with a large logarithm $\ln(1/\delta)$, and a loop resolves it only in the window
\begin{equation}
\frac{\Omega}{\omega}\ll\delta\ll1 .
\label{eq:cap}
\end{equation}
We evaluate Eq.~(\ref{eq:sep}) at the lower edge $\delta\sim\Omega/\omega$ of this window and find that the largest Hannay angle a classical loop can resolve is of order
\begin{equation}
\Delta\Theta_{\max}\sim\pi^2\sqrt{1-1/\kappa}\;\frac{\omega}{\Omega}\,\ln^{-2}\frac{\omega}{\Omega}.
\end{equation}

\begin{figure}[t]
\centering
\includegraphics[width=15cm]{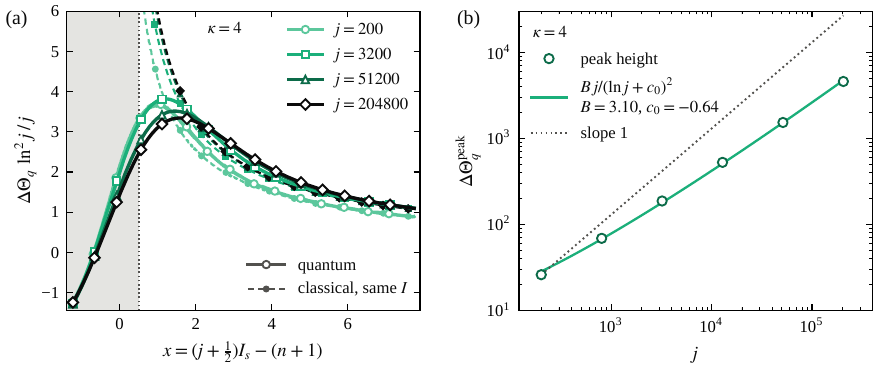}
\caption{For $\kappa=4$ quantum mechanics rounds the separatrix divergence into a peak that grows more slowly than $j$. (a) Quantum Hannay angle $\Delta\Theta_q$ of Eq.~(\ref{eq:DTq}) divided by $j/\ln^2 j$, against the number of quanta $x=(j+\tfrac12)I_s-(n+1)$ between the pair $(n,n+1)$ and the separatrix. Solid lines with open markers show $j=200$, 3200, 51200 and 204800. Dashed lines with small filled markers show the classical value at the same action, and the marker shape labels $j$. To sweep $x$ continuously, $\kappa$ is scanned over a window around 4 that shrinks as $1/j$. For $x<0$ the midpoint action of the pair lies above the separatrix. For $x<\tfrac12$ the upper level lies above the separatrix in the semiclassical count. There it belongs to no librating doublet, and Eq.~(\ref{eq:DTq}) does not apply. The shading and the dotted line mark this region. (b) Peak height $\Delta\Theta_q^{\rm peak}$ against $j$ (open circles), located by a quadratic fit through the seven points nearest the maximum of each $\kappa$ scan. The solid line is the fit $\Delta\Theta_q^{\rm peak}=Bj/(\ln j+c_0)^2$ with $B=3.10$ and $c_0=-0.64$, obtained as a linear fit of $(j/\Delta\Theta_q^{\rm peak})^{1/2}$ against $\ln j$. The line covers the computed range $200\le j\le204800$ and deviates from the data by at most 10\%. We show this phenomenological form because the data do not single out an asymptotic law and because Eq.~(\ref{eq:sep}) suggests growth as $j/\ln^2j$ at a fixed number of quanta from the separatrix. The dotted line has slope 1.}
\label{fig:esqpt}
\end{figure}

The loop rate is one cutoff of the divergence, and for a spin $j$ we expect quantum mechanics to supply a second one, because the levels carry discrete actions. To measure this cutoff we diagonalized $H_q=(\kappa J_x^2+J_z^2)/(2j)$ for $\kappa=4$ up to $j=204800$. This operator is $j$ times Eq.~(\ref{eq:H}) in the principal frame with $b=1$ and $\mathbf S=\mathbf J/j$. We set $\hbar=1$, so that energy differences of $H_q$ are also rates. We evaluated Eq.~(\ref{eq:DTq}) for each pair of neighboring librating doublets. In Fig.~\ref{fig:esqpt}(a) the quantum Hannay angle follows the classical curve and saturates once the pair comes within one to two quanta of action of the separatrix. One quantum of action is $1/(j+\tfrac12)$. We find that for $j\ge800$ the peak is 0.83 times the classical value at the same action, and it lies 1.1 to 1.6 quanta from the separatrix.

Over the computed range the peak height $\Delta\Theta_q^{\rm peak}$ grows more slowly than the spin length $j$. It increases from 26 at $j=200$ to 4577 at $j=204800$ [Fig.~\ref{fig:esqpt}(b)], and we measure a local exponent $\d\ln\Delta\Theta_q^{\rm peak}/\d\ln j$ that rises from 0.70 to 0.79 over three decades of $j$. A peak at a fixed number of quanta from the separatrix, where $\delta\propto1/j$, would grow as $j/\ln^2j$ by Eq.~(\ref{eq:sep}). We test this estimate by multiplying the peak heights of Fig.~\ref{fig:esqpt}(b) by $\ln^2j/j$. The product falls from 3.9 at $j=800$ to 3.3 at $j=204800$ and is 3.7 at $j=200$. We attribute this fall to the slow drift of the peak position, and the computed sizes do not single out an asymptotic law. Yuan and coworkers differentiated the Berry phase with respect to the coupling and fitted an exponent of about 0.6 at comparable sizes \cite{yuan2012}. Over the sizes $j=200$ to 3200 we find local exponents of 0.70 to 0.72 for the Hannay angle. The two quantities differ in the variable of the derivative, and both exponents are effective values at finite size.

The quantum Hannay angle of Eq.~(\ref{eq:DTq}) stays defined at the peak. A loop realizes it as a holonomy when the loop rate lies between the tunnel splitting of the doublets and the distance between the centers of neighboring doublets. The loop must be fast compared with the splitting, so that the state localized near $+S_y$ does not tunnel to $-S_y$ while the axes turn. It must be slow compared with the distance between neighboring doublets to stay adiabatic. In the bulk the splitting is exponentially small in $j$ and the window of loop rates is wide. At the peak we find that the splitting of the upper doublet is 0.30 to 0.33 of the distance between the centers of this doublet and the next for every $j$ we computed. The two bounds on the loop rate thus differ by a factor of 3.0 to 3.4, and a loop meets both conditions only marginally.

\section{Hannay 2-form and classical metric beyond linear order}
\label{sec:three}

The first anharmonic term breaks the hyperbolic geometry behind the de Sitter reading of Ref.~\cite{kam2017}. It gives the Hannay 2-form and the curvature form of the classical metric different corrections, and these corrections depend on the position on the hyperbolic plane. In the linear theory the Hannay 2-form $W$, whose flux through the loop is $\Delta\Theta$, is half the area form of the unit hyperbolic slice \cite{kam2017}. Gonz\'alez, Guti\'errez-Ruiz and Vergara defined the classical metric as the counterpart of the quantum metric tensor for the tori of an integrable system \cite{gonzalez2019}. It is a metric on parameter space at fixed action, and it measures how much a torus changes under a change of parameters. Its components are the covariances $g_{ij}=\langle\mathcal G_i\mathcal G_j\rangle-\langle\mathcal G_i\rangle\langle\mathcal G_j\rangle$ over the torus. Here $\mathcal G_i$ generates the deformation of the torus under a change of the parameter $i$, and it is the time integral of the fluctuation $\partial_iH-\langle\partial_iH\rangle$ along the orbit. In the linear theory we find that this metric is $(I^2/8)$ times the metric of the hyperbolic plane (Appendix~\ref{app:metric}). We write $K_G$ for its Gaussian curvature and $\d A$ for its area form, and we call $K_G\,\d A$ its curvature form. The linear theory thus obeys the identity $W=-\tfrac12K_G\,\d A$. The 2-form $W$ and the metric together make up the classical analog of the quantum geometric tensor \cite{kolodrubetz2017,bermudez2024}.

Both quantities are known beyond the harmonic order for other systems, and we compute them for the generalized top. The classical metric has been computed in closed form for quadratic Hamiltonians \cite{gonzalez2019,alvarez2020}, perturbatively for the quartic and double-well oscillators \cite{gonzalez2019,gonzalez2024} and with a Fourier series for the non-integrable Pullen--Edmonds model \cite{hernandez2026}. For the LMG model it is known in the harmonic approximation \cite{gonzalez2021}, and the quantum metric of the same model is known in the Holstein--Primakoff approximation \cite{gutierrez2021}. First-order nonlinear corrections to a Hannay angle have been obtained for a quartic generalized oscillator \cite{usatenko1998}.

\begin{figure}[t]
\centering
\includegraphics[width=8.5cm]{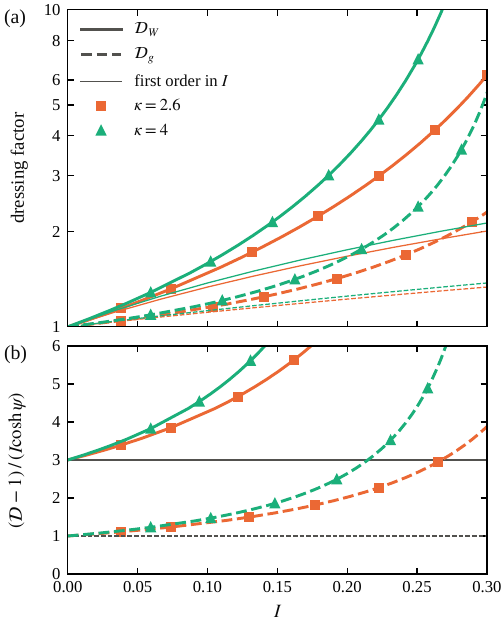}
\caption{The Hannay 2-form acquires a larger correction than the curvature form of the classical metric. (a) Dressing factors $\DW$ of the Hannay 2-form (solid) and $\Dg$ of the curvature form of the classical metric (dashed) relative to their linear values. Squares label the curves for $\kappa=2.6$ and triangles those for $\kappa=4$. Thin lines show the first-order results $1+3I\cosh\psi$ and $1+I\cosh\psi$ of Eq.~(\ref{eq:three}). The vertical axis is logarithmic. (b) The same factors as $(\mathcal D-1)/(I\cosh\psi)$. As $I\to0$ they tend to the first-order values 3 for $\DW$ and 1 for $\Dg$ (thin lines).}
\label{fig:three}
\end{figure}

At first order in $I$ we find that the correction to the Hannay 2-form is three times that to the curvature form of the classical metric. We compare the two through the dressing factors $\DW$ and $\Dg$, which are the Hannay 2-form and the curvature form of the classical metric divided by their linear values. Both equal 1 as $I\to0$, and the linear identity $W=-\tfrac12K_G\,\d A$ holds at finite amplitude if and only if $\DW=\Dg$. We take $\DW$ from its closed form in Eq.~(\ref{eq:DWclosed}) of Appendix~\ref{app:heun} and $\Dg$ from the Gaussian curvature of the closed-form metric components of Appendix~\ref{app:metric}. Expanding both in the action, we obtain
\begin{align}
\DW&=1+3I\cosh\psi+\tfrac{15}{4}(3\cosh^2\psi-1)I^2+O(I^3),\nonumber\\
\Dg&=1+I\cosh\psi+\tfrac{17}{16}(3\cosh^2\psi-1)I^2+O(I^3).
\label{eq:three}
\end{align}
We obtained the first-order coefficients in exact arithmetic from the power series of $v$ in $y$ (Appendix~\ref{app:three}). We checked the second-order coefficients against the closed forms at $\kappa=2.6$ and 4. No relation of the form $W=f(I)\times K_G\,\d A$ holds beyond linear order, because the ratio $\DW/\Dg=1+2I\cosh\psi+O(I^2)$ depends on the position on the hyperbolic plane. The factors $\DW$ and $\Dg$ are defined on a single slice of fixed $\omega$. Their comparison thus does not depend on whether the slices are embedded in the Minkowski space of Section~\ref{sec:model} or in the de Sitter universe of Ref.~\cite{kam2017}. For $\kappa=2.6$ we find the pairs $(\DW,\Dg)$ to be $(1.0345,1.0115)$, $(1.476,1.150)$ and $(6.21,2.30)$ at $I=0.01$, $0.1$ and $0.3$. Figure~\ref{fig:three}(a) compares the exact factors with their first-order values, and Fig.~\ref{fig:three}(b) shows that $(\mathcal D-1)/(I\cosh\psi)$ tends to 3 for $\DW$ and to 1 for $\Dg$ as $I\to0$. At $I=0.05$ the exact $\DW$ exceeds its first-order value by 2.5\% for $\kappa=2.6$ and by 3.5\% for $\kappa=4$. The first-order slopes scale with $\cosh\psi$, so both corrections are larger for $\kappa=4$.

Through second order both corrections depend on the position on the hyperbolic plane only through $\cosh\psi=T/\omega$. The same variable sets the first anharmonic term of the energy, $E=\omega(I-\tfrac12I^2\cosh\psi)$ up to terms of order $I^3$. The corrections of Eq.~(\ref{eq:three}) are thus sums of Legendre polynomials $P_\ell(\cosh\psi)$, since $3\cosh^2\psi-1=2P_2(\cosh\psi)$. These are eigenfunctions of the Laplacian of the hyperbolic plane with eigenvalue $\ell(\ell+1)$, and in Appendix~\ref{app:three} we use this property to obtain $\Dg$ from a conformal correction of the metric proportional to $\cosh\psi$. Through second order each order in the action is a single harmonic, $P_1$ and then $P_2$. At third order both factors contain $P_3$ and $P_1$ (Appendix~\ref{app:three}), so the order in the action no longer selects one harmonic.

The factor 3 arises because the nonlinearity makes three equal first-order contributions to the Hannay 2-form and one to the curvature form of the classical metric. We see this in the equal-area map $S_{x,z}=(q,p)\sqrt{1-(q^2+p^2)/4}$ with $S_y=1-(q^2+p^2)/2$, which sends the sphere onto the disk $q^2+p^2\le4$. The map preserves area, and the area form of the unit sphere is its symplectic form, so $q$ and $p$ are canonical coordinates. The map brings $2H/b$ to the form $h=Q\,(1-\varepsilon Q_0)$ with $Q=\kappa q^2+p^2$ and $Q_0=q^2+p^2$. Here $\varepsilon=1/4$ for the unit sphere and $Q_0=2(1-S_y)$ generates the loop (Appendix~\ref{app:three}). At first order in $\varepsilon$ the nonlinearity shifts the energy surfaces, so that the tori $h=h_*$ coincide with the tori of the linear form $Q-\varepsilon h_*\,Q_0$. The same nonlinearity slows the flow on each torus by the factor $1-\varepsilon Q_0$, which reweights the time averages. The Hannay 2-form is an action derivative of $\langle Q_0\rangle$. The shift of the tori thus enters it twice, once at fixed action and once through the dependence of the shift on the action. The slowing of the flow on each torus adds the third contribution. The classical metric is a covariance on the shifted torus and receives the shift once. In the metric the slowing factor cancels against the change of the angle variable in the deformation generators. The reweighting of the average adds a covariance between $Q_0$ and products of these generators. This covariance vanishes because on a linear torus $Q_0$ and the products contain different nonzero angular harmonics.

The same construction applies to a Hamiltonian quadratic in the generators of $SU(2)$ at spin $j$ or of $SU(1,1)$ at Bargmann index $k$ \cite{zhang1990,kam2023book}. The Hamiltonian has no linear terms, and the loop turns it about the axis of its stable fixed point. For these Hamiltonians we find that the factor 3 is the same, and the Gaussian curvature $K_{\rm ps}$ of the classical phase space fixes the size and the sign of both first-order corrections. Here the phase space of spin $j$ is the sphere of radius $\sqrt j$ and the phase space of $SU(1,1)$ at index $k$ is the hyperboloid of radius $\sqrt k$, so that their area forms equal their symplectic forms. Only $\varepsilon$ changes, and its values $1/(4j)$ and $-1/(4k)$ equal one quarter of $K_{\rm ps}$. With the action measured in the natural units of each phase space, the first-order result becomes $\DW=1+3K_{\rm ps}I\cosh\psi$ and $\Dg=1+K_{\rm ps}I\cosh\psi$. We computed the $SU(1,1)$ case directly on the hyperboloid for $k=1$ and 2 with $\kappa=1.6$, 2.6 and 4. The extrapolated slopes are $-3\cosh\psi/k$ and $-\cosh\psi/k$ to better than $10^{-5}$.

\section{The wall of a torus at finite amplitude}
\label{sec:geometry}

The separatrix also limits the parameters at which a torus of action $I$ exists, so we ask where this region ends. The torus touches the separatrix at the finite anisotropy $\kappa_s=\csc^2(\pi I/2)$ and ceases to exist beyond it, while the minimum at $+S_y$ stays stable on both sides of this wall. The linear theory has its stability boundary at infinite anisotropy instead, on the linear cone $R=T$. There $b\to0$ and the energy barrier $b/2$ between the minima at $\pm S_y$ and the saddles at $\pm S_z$ closes. At finite amplitude the region that carries a torus of action $I$ ends at a wall inside the linear cone, because the torus exists only while $I<I_s(\kappa)$. Inverting Eq.~(\ref{eq:Is}), we obtain the critical rapidity $\psi_s(I)=\ln\csc(\pi I/2)$, which corresponds to the wall [Fig.~\ref{fig:model}(b)]
\begin{equation}
R=T\tanh\psi_s(I),\qquad \tanh\psi_s(I)=\frac{\cos^2(\pi I/2)}{1+\sin^2(\pi I/2)} .
\label{eq:wall}
\end{equation}
At fixed $\omega$ a torus of action $I$ is thus confined to a disk of finite hyperbolic radius $\psi_s(I)$, and the wall at $I=1/2$ has $\tanh\psi_s=1/3$.

\begin{figure}[t]
\centering
\includegraphics[width=15cm]{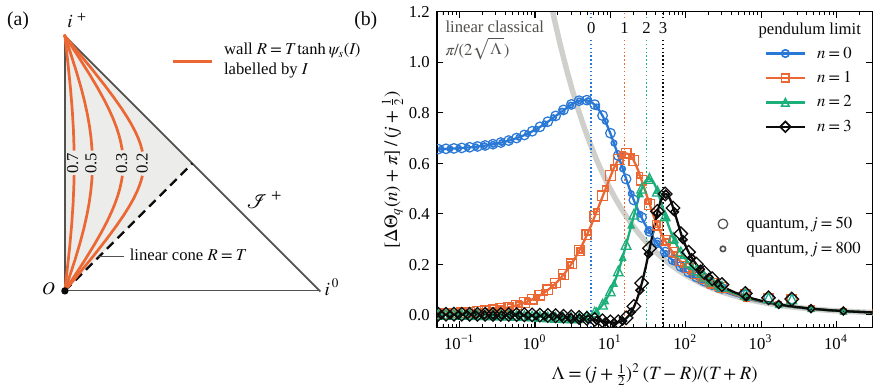}
\caption{The linear stability boundary is a null cone, while a torus of finite action exists only inside a timelike wall at finite anisotropy (a). Near the linear cone the quantum Hannay angle of a spin $j$ has maxima that grow linearly in $j$ (b). (a) Conformal diagram of the quadrant $T\ge0$ and $R\ge0$ in the Killing metric, plotted with $\sigma_c$ horizontal and $\tau_c$ vertical, where $T\pm R=\tan[(\tau_c\pm\sigma_c)/2]$. The lower edge from $O$ to $i^0$ is the axis $T=0$. The left edge from $O$ to $i^+$ is the isotropic axis $R=0$. The stable region is the Milne wedge of $(2+1)$-dimensional Minkowski space. The apex $O$ is the origin $T=R=0$. The label $\mathscr I^+$ marks future null infinity. The labels $i^+$ and $i^0$ mark future timelike infinity and spatial infinity. Gray shading marks the stable region. The black dashed line is the linear cone $R=T$, which is null. Orange lines are the finite-amplitude walls $R=T\tanh\psi_s(I)$ of Eq.~(\ref{eq:wall}) for $I=0.2$, 0.3, 0.5 and 0.7. The number on each wall gives $I$. (b) The quantity $(\Delta\Theta_q(n)+\pi)/(j+\tfrac12)$ near the linear cone against $\Lambda=(j+\tfrac12)^2(T-R)/(T+R)$ for $n=0$ to 3. Solid lines give the pendulum (Mathieu) limit. Open markers show the quantum values for $j=50$ (large) and $j=800$ (small), and the marker shape gives $n$. Dotted vertical lines mark the semiclassical wall of level $n+1$ for the curve of the same $n$, and the number above each line gives $n$. The wide gray curve $\pi/(2\sqrt\Lambda)$ is the linear classical value $\pi\cosh\psi/(j+\tfrac12)$ at large $\Lambda$. The pendulum limit holds for $\Lambda\ll(j+\tfrac12)^2$, and the $j=50$ markers leave the lines as $\Lambda$ approaches $(50.5)^2$.}
\label{fig:geometry}
\end{figure}

A Lorentzian metric on the parameter space gives the two boundaries different causal types. Binary quadratic forms can be identified with the Lie algebra of $SL(2,\mathbb R)$, whose Killing form is proportional to $\omega^2=\alpha\gamma-\beta^2=T^2-X^2-Y^2$. This form is the Minkowski metric $\d T^2-\d X^2-\d Y^2$ of Section~\ref{sec:model}, and we call it the Killing metric. In this metric the stable region $\omega^2>0$ with $T>0$ is the interior of the future light cone, which is the Milne wedge of $(2+1)$-dimensional Minkowski space. The hyperboloids $\omega=\mathrm{const}$ are the hyperbolic planes of the linear theory. On the surface $R=T\tanh\psi$ the anisotropy is $\kappa=e^{2\psi}$, so $\tanh\psi=(\kappa-1)/(\kappa+1)$. The surface is null in this metric for $\tanh\psi=1$ and timelike for $\tanh\psi<1$. A point of the parameter space is timelike, null or spacelike when the small oscillations about $\pm S_y$ are stable, marginal or unstable. On the null cone $\omega$ vanishes and the well closes for every orbit at once. On a wall $\tanh\psi_s<1$, so $\omega$ stays finite and the minimum remains stable, and the orbit of action $I$ alone is lost at the separatrix. The cone is the limit of the walls as $I\to0$. In the conformal diagram of Fig.~\ref{fig:geometry}(a) the null boundary of the linear theory runs from the apex $O$ to the middle of future null infinity $\mathscr I^+$. Each finite-amplitude wall ends at future timelike infinity $i^+$ instead, because it keeps the finite anisotropy $\kappa_s$ as $T\to\infty$. No field propagates on the Killing metric, and the metric does not respond to the motion of the spin.

When a slow drift of the parameters brings the torus of action $I$ to the wall, it drives the orbit onto the separatrix. There the action stops being an adiabatic invariant. The Hannay angle diverges there as in Eq.~(\ref{eq:sep}), and the spin is captured into one of the circulating orbits with a probability set by the phase-space flux \cite{neishtadt1975,cary1986,neishtadt2022}. If the principal axes also turn at the loop rate $\Omega$, the wall moves by $\Omega/\omega$ in action according to Eq.~(\ref{eq:Ish}).

At the wall the classical metric of the tori becomes singular. In the linear theory each slice of fixed $I$ is a complete hyperbolic plane of curvature radius $I/(2\sqrt2)$. At finite amplitude the slice becomes a disk of finite radius in this metric. At $I=0.3$ we find a distance of 0.110 from the center of the slice to the wall, and the boundary circle at the wall collapses to a point. As the torus approaches the wall it spends logarithmically long times near the saddles, where $S_y=0$. The fluctuation of $S_y$ over the orbit thus vanishes, and the circle $\psi=\psi_s$ has zero circumference. With $s$ the distance to the wall in the classical metric, the Gaussian curvature diverges as $K_G\simeq1/[2s^2\ln(1/s)]$ at leading order. The Hannay 2-form per unit area of this metric diverges as $\pi^2/[2\sqrt6\,s^2\ln^{3/2}(1/s)]$, more slowly than $K_G$ by a factor of order $\ln^{-1/2}(1/s)$ (Appendix~\ref{app:metric}).

The linear cone carries a singularity of its own, which Ref.~\cite{kam2017} noted in the Berry curvature of the linear theory. The quantum metric and the Berry curvature of the LMG model in the Holstein--Primakoff approximation are singular on the corresponding phase boundary \cite{gutierrez2021}. The Hannay 2-form $W$ is the semiclassical limit of the action derivative of the Berry curvature, and in the linear theory the Hannay angle diverges on the cone. For a spin $j$ we find that this divergence becomes a maximum of $\Delta\Theta_q$ that grows linearly in $j$. It lies near the linear cone, at the wall of the upper level of the pair.

To resolve the maximum we approach the cone at fixed $\Lambda=(j+\tfrac12)^2(T-R)/(T+R)$. For the low-lying doublets in this limit $H_q$ reduces to $\kappa/(2j)$ times the quantum pendulum $H_{\rm p}=J_x^2+\Lambda\cos^2\theta$, whose eigenstates are Mathieu functions (Appendix~\ref{app:quantum}). Here $\theta$ is the angle of $\mathbf S$ about the $S_x$ axis measured from $+S_z$, and $J_x$ is its conjugate momentum. The potential $\Lambda\cos^2\theta$ vanishes at $\pm S_y$ and equals $\Lambda$ at $\pm S_z$, so $\Lambda=(j+\tfrac12)^2/\kappa$ is the height of the barrier between the two wells. We find that the expectation values $\langle J_y\rangle_n$ stay finite at the cone, where $\langle J_y\rangle_0\to(j+\tfrac12)/\sqrt2$. Figure~\ref{fig:geometry}(b) shows that the quantity $\Delta\Theta_q$ of Eq.~(\ref{eq:DTq}) for the pair $(n,n+1)$ has a maximum $M^*_n(j+\tfrac12)-\pi$ with $M^*_n=0.8502$, $0.6387$, $0.5393$ and $0.4778$ for $n=0$ to 3. The semiclassical wall of level $n+1$ lies at $\sqrt\Lambda=\pi(n+\tfrac32)/2$, where $I_{n+1}$ reaches the wall of Eq.~(\ref{eq:wall}). The maxima for $n=1$ to 3 lie at 1.04 to 1.08 times this value of $\Lambda$, on the side of the wall where the torus of action $I_{n+1}$ exists. The maximum for $n=0$ lies at 0.80 times it, between the wall and the linear cone. At the maxima we find that the splitting of the upper doublet is 0.40 to 0.51 of the distance between the centers of this doublet and the next. The two bounds on the loop rate of Section~\ref{sec:sep} thus differ by a factor of 2 to 2.5 at the maxima, below the factor of 3.0 to 3.4 at the ESQPT peak. These maxima differ from the ESQPT peak in their scaling. At the ESQPT the well holds of order $j$ doublets, and the logarithm of Eq.~(\ref{eq:sep}) enters through $\ln j$. Near the cone the well holds $2\sqrt\Lambda/\pi$ doublets at fixed $\Lambda$, and $\langle J_y\rangle_n$ scales with $j+\tfrac12$ without a logarithm.

\section{Reading the Hannay angle from frequencies}
\label{sec:exp}

A map of the precession frequency $\nu$ against the action $I$ determines the Hannay angle of every orbit below the separatrix without performing the loop. Since $E''(I)=\d\nu/\d I$, Eq.~(\ref{eq:DT}) expresses the Hannay angle through the amplitude dependence of this frequency,
\begin{equation}
\Delta\Theta(I)=-\pi\left(1+\frac{1}{\omega}\frac{\d\nu}{\d I}\right).
\label{eq:freq}
\end{equation}
Equation~(\ref{eq:freq}) holds for a Hamiltonian quadratic in $S_x$ and $S_z$. For anisotropy of higher order we find that Eq.~(\ref{eq:Sy}) remains valid with $\omega$ replaced by an amplitude-dependent frequency $\nu_p$. For any Hamiltonian $H(S_x,S_z)$ the projection of the motion on the $(S_x,S_z)$ plane follows the canonical flow of $H$ in the rescaled time $\tau$ with $\d\tau=S_y\,\d t$. The orbit average of $S_y$ is thus $\langle S_y\rangle=\nu/\nu_p$, where $\nu_p$ is the frequency of the same function $H$ on the plane. For a loop that turns such a Hamiltonian about the $S_y$ axis the loop term becomes $-\pi\,\partial_I(\nu/\nu_p)$. In magnets with anisotropy beyond quadratic order and in nonlinear optical polarization, a frequency reading thus needs $\nu_p$ as well as $\nu$.

Golin and Marmi identified classes of systems whose Hannay angles show up as measurable precession \cite{golinmarmi1989,golinmarmi1990}, and a Hannay phase has been measured in an electronic analog of the Foucault pendulum \cite{fanchiotti2022}. Geometric angles of anisotropic oscillators and their realization in Rydberg atoms were analyzed recently \cite{suzuki2025,sinitsyn2025}. With Eq.~(\ref{eq:freq}) we extend such precession readings to the generalized top up to its separatrix.

A biaxial macrospin can turn a measured nonlinear frequency shift into its Hannay angle through Eq.~(\ref{eq:freq}). In magnetism the amplitude dependence of the precession frequency is the nonlinear frequency shift of large-angle magnetization dynamics \cite{slavin2009}. A macrospin with biaxial anisotropy and no applied field has the form of Eq.~(\ref{eq:H}), with the easy axis along $y$. Its libration about the easy axis is the orbit around $+S_y$, and the separatrix is the switching boundary between the two easy directions \cite{bertotti2009}. R\"uckriegel and Duine studied the Hannay angle of such a magnet under a rotating anisotropy in the linear regime \cite{ruckriegel2020}. With Eq.~(\ref{eq:freq}) we extend their result to libration of any amplitude below the switching boundary. Damping limits how closely a measurement can approach this boundary, and we give the limit at the end of this section. The polarization of light in the fiber of Ref.~\cite{kam2026optcom} reproduces the orbits and the separatrix of a generalized LMG model, with the propagation distance in the role of time. Its Hamiltonian takes the form of Eq.~(\ref{eq:H}) when its linear term vanishes, and the frequency reading then needs the period of the polarization along the fiber as a function of the action.

A static field $h_y$ along the rotation axis can replace the loop. In the rotating frame the loop adds $-\dot\varphi S_y$ to the Hamiltonian, and the field adds a term of the same type. For the Hamiltonian $H+h_yS_y$ we derive the Hannay angle
\begin{equation}
\Delta\Theta=-\pi-\pi\,\frac{\partial\nu}{\partial h_y}\bigg|_{I,\,h_y=0}.
\label{eq:bias}
\end{equation}
We obtain Eq.~(\ref{eq:bias}) from the loop term $-\pi\,\partial_I\langle S_y\rangle$ of Section~\ref{sec:exact}, since $\partial_{h_y}E|_I=\langle S_y\rangle$ gives $\partial_{h_y}\nu|_I=\partial_I\langle S_y\rangle$. For a spin $j$ the corresponding quantity follows from the slope of the levels localized near $+S_y$. For the Hamiltonian $H_q+h_yJ_y$ it reads $\Delta\Theta_q(n)=-\pi-\pi\,\partial(E_{n+1}-E_n)/\partial h_y$, where $E_n$ is the energy of $|n,+\rangle$. The bias must exceed the doublet splitting so that the levels are localized, and it must stay below the distance between the centers of neighboring doublets.

The static frequency map of Eq.~(\ref{eq:freq}) needs no loop, so it tolerates faster damping than the loop protocols. It requires that the precession frequency be resolved as a function of the action, which holds when the damping rate $\Gamma$ is small on the scale of one precession period ($\Gamma\ll\nu$). For a macrospin with Gilbert damping constant $\alpha_{\rm G}$ the energy of small orbits decays at the rate $\Gamma=\alpha_{\rm G}(a+b)$. Near the separatrix the damping removes the energy $4\alpha_{\rm G}b\sqrt{\kappa-1}$ in each period and thus lowers the action by this energy divided by $\nu$. The frequency map resolves the Hannay angle at the distance $\delta$ only if this loss is small compared with $\delta$. For $\kappa=2.6$ and $\alpha_{\rm G}=10^{-3}$ the loss equals $\delta/5$ at $\delta=0.034$, where $I=0.92\,I_s$ and $\Delta\Theta=5.7$. For $\alpha_{\rm G}=10^{-2}$ it does so at $I=0.59\,I_s$, where $\Delta\Theta=1.1$. The small-orbit value is 0.37. A loop of the principal axes must be adiabatic with $\Omega\ll\nu$ and keep the distance $\delta\gg\Omega/\omega$ from the separatrix [Eq.~(\ref{eq:cap})]. Damping or decoherence must be slow on the scale of the loop, $\Gamma\ll\Omega$. A quantum loop must also satisfy the rate window of Section~\ref{sec:sep}.

Two other platforms carry terms linear in the spin or in the populations and need a separate treatment. The two-mode condensate realizes the related Hamiltonian with a linear term \cite{zibold2010,smerzi1997,raghavan1999}, for which Eq.~(\ref{eq:Sy}) takes a different form. The ESQPT phase diagram was mapped in a spin-1 condensate, an atomic ferromagnetic quantum gas \cite{meyerhoppe2023}. Its quadratic Zeeman energy enters linearly in the populations of the Zeeman levels. We leave these two platforms and a platform-specific proposal to future work.

\section{Conclusions}
\label{sec:concl}

We have shown that the Hannay angle of the generalized top diverges as $1/[\delta\ln^2(1/\delta)]$ at the separatrix. The divergence is the classical signature of the ESQPT in the geometric phase, because the Hannay angle measures the anharmonicity of the precession and the anharmonicity follows from the level density and its slope. The result rests on the identity $\langle S_y\rangle=\nu/\omega$, which holds for every orbit below the separatrix. Yuan and coworkers found numerically that the derivative of the Berry phase with respect to the coupling becomes singular at the ESQPT of the LMG model \cite{yuan2012,yuan2015}. The Hannay angle is the semiclassical limit of the corresponding derivative with respect to the action.

A loop of finite rate cuts the divergence off at $\delta\sim\Omega/\omega$. For a spin $j$ with $\kappa=4$ the divergence becomes a finite peak that grows more slowly than $j$ over three decades of $j$, and the computed sizes do not single out its asymptotic law. In the bulk of the well the quantum Hannay angle $\Delta\Theta_q$ agrees with the classical result up to a deviation that decreases as $1/j^2$.

In the energy the precession period is a Heun function, and the Hannay angle and the Hannay 2-form are closed forms in this function and its derivative. As functions of the action neither $E(I)$ nor the Hannay angle satisfies a linear differential equation with polynomial coefficients (Theorem~\ref{thm:nonhol}). The separatrix is a fixed singular point of the Heun equation in the energy and a singularity of Eq.~(\ref{eq:ode3}) in the action whose position depends on the initial data. The same absence of a linear equation holds at every compact separatrix through nondegenerate saddles of a real-analytic Hamiltonian with one degree of freedom (Theorem~\ref{thm:general}). The logarithmic slowing at a saddle thus underlies both the ESQPT and this property of $E(I)$.

The first anharmonic term breaks the hyperbolic geometry of the linear theory that underlies the de Sitter reading of Ref.~\cite{kam2017}. At first order in the action the correction to the Hannay 2-form is three times that to the curvature form of the classical metric, for quadratic Hamiltonians of $SU(2)$ and $SU(1,1)$ without linear terms. In the Killing metric of the parameter space the region that carries an orbit of action $I$ ends at a timelike wall inside the null cone $R=T$ of the linear theory. On the cone the linear frequency vanishes and every orbit is lost at once. On the wall the minimum at $+S_y$ stays stable, and the orbit of action $I$ alone is lost at the separatrix. The classical metric is singular at the wall. For a spin $j$ the divergence of the linear theory at the cone becomes a maximum of $\Delta\Theta_q$ that grows linearly in $j$. A loop meets the rate conditions at either quantum maximum only marginally, because the doublet splitting is 0.30 to 0.51 of the distance between the centers of neighboring doublets.

Because the Hannay angle measures the anharmonicity, the nonlinear frequency shift of a biaxial macrospin without applied field determines it without a loop. This reading requires a Hamiltonian quadratic in $S_x$ and $S_z$ and damping that is slow on the scale of one precession period, $\Gamma\ll\nu$. A static field along the rotation axis gives the same quantity through the field slope of the precession frequency [Eq.~(\ref{eq:bias})]. Terms linear in the spin change the identity, so the two-mode condensate, the spin-1 ferromagnetic gas and the optical fiber of Ref.~\cite{kam2026optcom} with its linear term need a separate treatment.

\ack{The authors declare no conflict of interest.

C.-F.K. conceived the problem, which continues the work of Ref.~\cite{kam2017}, chose the model and the adiabatic loop and directed the research. C.-F.K. identified the physical content of the results, in particular the reading of the Hannay angle as a measure of the anharmonicity and the role of the anisotropy. C.-F.K. also decided which results enter the paper. The authors used the AI assistant Claude (Anthropic, models Opus~5.5 and Fable~5.2) as a computational and writing aid. At their direction it performed symbolic derivations, numerical computations and literature searches, prepared drafts of the text and wrote the Lean~4 formalization provided as supplementary data. The Lean kernel verifies the formal proofs independently of the assistant. The main formulas agree with direct integration of the equations of motion, with exact diagonalization and with their analytic limits. The authors reviewed the derivations and the text and take full responsibility for the content.}

\funding{C.-F.K. acknowledges financial support from the European Union and the R\'egion R\'eunion, France, under POE FEDER 2021--2027 Grant No.~2025-0954-007180. E.-J.K. acknowledges financial support from the National Science and Technology Council (NSTC) of Taiwan under Grant No.~NSTC~114-2112-M-A49-036-MY3.}

\data{The data and code that support the findings of this study are openly available at the following DOI: \url{https://doi.org/10.5281/zenodo.24641073} \cite{kam2026zenodo}. The archive contains the code that produces every figure, the exact-diagonalization data and the Lean~4 formalization. The Lean~4 source is also provided as supplementary data (HannayLean.zip) and at \url{https://github.com/dubussygauss-lab/HannayLean}.}

\suppdata{The Supplementary Material contains the complete proofs of Theorems~\ref{thm:nonhol} and \ref{thm:general}, the derivation of the logarithmic period at nondegenerate saddles and the same argument for the simple pendulum. It also contains a numerical search that finds no linear recurrence for the Taylor coefficients of the energy. The supplementary data file HannayLean.zip contains the Lean~4 formalization of the proof.}
\appendix

\section{Hannay angle of the rotation loop}
\label{app:loop}

Let $H_0$ be the Hamiltonian (\ref{eq:H}) in its principal frame and $\mathcal R_\varphi$ the rotation by $\varphi$ about the $S_y$ axis. The loop is the family $H_\varphi(\mathbf S)=H_0(\mathcal R_\varphi^{-1}\mathbf S)$ for $\varphi(t)$ increasing slowly from $0$ to $\pi$. To separate the slow turning of the axes from the fast motion on the tori, we pass to the rotating variables $\mathbf S'=\mathcal R_\varphi^{-1}\mathbf S$. In these variables the equations of motion are generated by
\begin{equation}
H'=H_0(\mathbf S')-\dot\varphi\,S'_y ,
\end{equation}
because $S_y$ generates rotations about the $S_y$ axis through the Poisson bracket. The term $-\dot\varphi S'_y$ is small and slowly varying. By first-order averaging on the tori of $H_0$ it shifts the energy at fixed action by $-\dot\varphi\langle S_y\rangle(I)$ and the frequency by $-\dot\varphi\,\partial_I\langle S_y\rangle$. Over the loop the angle variable of the rotating frame thus acquires the shift
\begin{equation}
-\int_0^{t_{\rm loop}}\dot\varphi\,\partial_I\langle S_y\rangle\,\d t=-\pi\,\partial_I\langle S_y\rangle
\end{equation}
beyond the dynamical phase $\int\nu\,\d t$. This shift is the known Hannay angle of a loop generated by a symmetry \cite{golin1989,marsden1990}.

The second term comes from the frame. At the end of the loop the rotating frame differs from the laboratory frame by the rotation $\mathcal R_\pi$, which maps $(S_x,S_z)$ to $(-S_x,-S_z)$. On an orbit around $+S_y$ this map sends $\chi$ to $\chi+\pi$. The angular velocity $\dot\chi=\omega S_y$ is the same at $\chi$ and $\chi+\pi$, so the map advances the angle variable by half a period, which is $\pi$. The return to the laboratory frame undoes this rotation, and the shift enters with a minus sign as the term $-\pi$. A shift by half a period is defined modulo $2\pi$, and the branch $-\pi$ makes $\Delta\Theta$ vanish for the isotropic top. Equation~(\ref{eq:Sy}) gives $\partial_I\langle S_y\rangle=\nu'(I)/\omega=E''(I)/\omega$, and the two terms add up to Eq.~(\ref{eq:DT}). These signs hold for a loop that turns the principal axes by $+\pi$ about $+S_y$. We checked Eq.~(\ref{eq:DT}) by numerical integration of the equations of motion with the ramp $\varphi(t)=\pi[t/t_{\rm loop}-\sin(2\pi t/t_{\rm loop})/(2\pi)]$. The checks cover $\kappa=1.6$, 2.6 and 4 at $I/I_s$ from 0.1 to 0.9 in steps of 0.2 and use the loop rates of Section~\ref{sec:exact} [Fig.~\ref{fig:exact}(a)].

Section~\ref{sec:three} compares the Hannay angle with the classical metric, so we also need it as a 2-form on the parameter plane. On the hyperbolic plane with coordinates $(\psi,\varphi)$ the same calculation gives the connection $\mathcal A=-[1+\eta(I,\psi)]\,\d\varphi$ with $\eta=E''(I)/\omega$. With $\kappa=e^{2\psi}$ the Hannay 2-form is $W=-\partial_\kappa\eta|_I\,\d\kappa\wedge\d\varphi$. Its flux through the disk of hyperbolic radius $\psi$ is $\Delta\Theta(\psi)$, and in the linear limit $W=\tfrac12\sinh\psi\,\d\psi\wedge\d(2\varphi)$.

\section{Elliptic and Heun forms}
\label{app:heun}

The orbits of the generalized top are Jacobi elliptic functions, so we can write the quantities of Section~\ref{sec:exact} through complete elliptic integrals. With the elliptic parameter $m=2E(a-b)/[b(a-2E)]$ the orbit in the principal frame is
\begin{equation}
S_x=\sqrt{\tfrac{2E}{a}}\,\mathrm{cn}(z|m),\quad S_z=\sqrt{\tfrac{2E}{b}}\,\mathrm{sn}(z|m),\quad S_y=\sqrt{1-y/\kappa}\;\mathrm{dn}(z|m),
\end{equation}
with the Jacobi elliptic functions sn, cn and dn of argument $z=\omega\sqrt{1-y/\kappa}\,t$. With $\chi=\mathrm{am}(z|m)$ these are the orbits of Section~\ref{sec:exact}, and Eq.~(\ref{eq:chidot}) holds because $\d\,\mathrm{am}(z|m)/\d z=\mathrm{dn}(z|m)$. In terms of the angle variable the argument is $z=2\Kell(m)\Theta/\pi$, which gives the spin components as functions of $I$ and $\Theta$ with $E$ and $m$ fixed by $I$. The mean of $\mathrm{dn}$ over a period is $\pi/[2\Kell(m)]$, so the orbit average of $S_y$ is $\pi\sqrt{1-y/\kappa}/[2\Kell(m)]$ in agreement with Eq.~(\ref{eq:Sy}). The frequency is $\nu=\pi\omega\sqrt{1-y/\kappa}/[2\Kell(m)]$, so that $v=\omega/\nu$ reads
\begin{equation}
v(y)=\left(1-\frac{y}{\kappa}\right)^{-1/2}{}_2F_1\!\left(\tfrac12,\tfrac12;1;m\right),\qquad m=\frac{y(\kappa-1)}{\kappa-y},
\label{eq:v}
\end{equation}
since ${}_2F_1(\tfrac12,\tfrac12;1;m)=2\Kell(m)/\pi$. With this frequency and $r=1/\kappa$, Eq.~(\ref{eq:main}) becomes
\begin{equation}
\Delta\Theta=\pi\left[\frac{\pi^2\big(\Eell(m)(1-r+rm)-(1-r)(1-m)\Kell(m)\big)}{4m(1-m)\sqrt r\,\Kell(m)^3}-1\right],
\end{equation}
with $\Eell$ the complete elliptic integral of the second kind. The action as a function of $m$ is
\begin{equation}
I=1-\frac{2}{\pi}\sqrt{\kappa\Big(1-\frac y\kappa\Big)}\left[\left(1+\frac{m}{\kappa-1}\right)\Pi(1-\kappa\,|\,m)-\frac{m}{\kappa-1}\Kell(m)\right],
\end{equation}
with $\Pi(n|m)=\int_0^{\pi/2}\d\theta/[(1-n\sin^2\theta)\sqrt{1-m\sin^2\theta}]$ and $y$ expressed through $m$ by Eq.~(\ref{eq:v}). Together these give $\Delta\Theta(I)$ in parametric form, which we use for the curves of Fig.~\ref{fig:exact}. We checked $I(m)$ against numerical quadrature of the enclosed area to $10^{-14}$.

The series expansion of Appendix~\ref{app:three} and the closed form of the Hannay 2-form below need the differential equation of $v$. The function $u(y)=\d I/\d y=v/(2\sqrt\kappa)$ satisfies Eq.~(\ref{eq:heunstd}), which we write in the self-adjoint form
\begin{equation}
\frac{\d}{\d y}\left(p(y)\frac{\d u}{\d y}\right)+\frac18\,p''(y)\,u=0,\; p(y)=y(y-1)(y-\kappa).
\label{eq:heunode}
\end{equation}
The change of variable $m(y)$ and the prefactor of Eq.~(\ref{eq:v}) turn the hypergeometric equation of $\Kell(m)$ into this equation and carry $\Kell(m)$ and $\Kell(1-m)$ into two independent solutions. We write $\Hl$ for the local Heun function of Ref.~\cite{dlmf31}, normalized to 1 at $y=0$. Its first two arguments are the third finite singular point $\kappa$ and the accessory parameter $(1+\kappa)/4$. The next two are the exponents $\tfrac12$ and $\tfrac32$ at infinity, and the last two fix the exponents $(0,0)$ at $y=0$ and $y=1$. The solution regular at $y=0$ is Eq.~(\ref{eq:heun}).
The second solution has a logarithm at $y=0$ and corresponds to the second period of the energy curve. The energy curve is the level set $H=E$ continued to complex values of $\mathbf S$. Papadopoulos and Dullin used the same Picard--Fuchs structure for the actions of the Euler top near its hyperbolic point \cite{papadopoulos2013}.

With the Heun equation we can write the Hannay 2-form at finite amplitude in closed form. We start from $W=-\partial_\kappa\eta|_I\,\d\kappa\wedge\d\varphi$ of Appendix~\ref{app:loop}. Equation~(\ref{eq:main}) gives $\eta=-2\sqrt\kappa\,v'/v^3$ with $v'=\d v/\d y$. The derivative is taken at fixed action, while $v$ is a function of $y$ and $\kappa$. The orbit average of $\partial_\kappa(\kappa S_x^2+S_z^2)$ is $\langle S_x^2\rangle=y[(m-1)\Kell+\Eell]/(\kappa m\Kell)$. It enters the standard relation $\partial_\kappa I|_y=-\langle S_x^2\rangle u$. This relation gives $\partial_\kappa y|_I=-\partial_\kappa I|_y/u=\langle S_x^2\rangle$, so that
\begin{equation}
\partial_\kappa\eta|_I=\partial_\kappa\eta|_y+\langle S_x^2\rangle\,\partial_y\eta .
\end{equation}
We differentiate Eq.~(\ref{eq:v}) with the derivatives of $\Kell$ and $\Eell$ with respect to $m$. In terms of $v$ and $v'$ this gives
\begin{equation}
\partial_\kappa v|_y=-\frac{y\,[v+2(y-1)v']}{2\kappa(\kappa-1)},\; \langle S_x^2\rangle=\frac{y(y-1)\,[v+2(y-\kappa)v']}{\kappa(\kappa-1)\,v}.
\end{equation}
We eliminate $v''$ with the Heun equation and divide by the linear value of $-\partial_\kappa\eta|_I$, which is $(\kappa-1)/(4\kappa^{3/2})$. The result is $W=\DW\,W_{\rm lin}$, with $W_{\rm lin}$ the linear 2-form of Appendix~\ref{app:loop} and
\begin{equation}
\DW=-\frac{4\kappa\left[v^3+(5y-2-2\kappa)v^2v'+4p'(y)\,v\,v'^2+12\,p(y)\,v'^3\right]}{(\kappa-1)^2\,v^5},
\label{eq:DWclosed}
\end{equation}
where all functions are evaluated at $y(I)$. The limit $y\to0$ gives $\DW=1$. We checked Eq.~(\ref{eq:DWclosed}) against a numerical derivative of $\eta$ at fixed action to 12 digits.

\section{Separatrix asymptotics}
\label{app:sep}

Near the separatrix $m\to1$, and we expand in $\mu=1-m$. The relations $1-y=(\kappa-1)\mu/(\kappa-\mu)$ and $\Kell(1-\mu)=\tfrac12\ln(16/\mu)+O(\mu\ln\mu)$ give $v\simeq\sqrt{\kappa/(\kappa-1)}\,\pi^{-1}\ln(16/\mu)$ and $v'\simeq\kappa^{3/2}/[\pi(\kappa-1)^{3/2}\mu]$. With $\Delta\Theta\simeq2\pi\sqrt\kappa\,v'/v^3$ from Eq.~(\ref{eq:main}) the Hannay angle becomes
\begin{equation}
\Delta\Theta\simeq\frac{2\pi^3\sqrt\kappa}{\mu\ln^3(1/\mu)} .
\label{eq:sepmu}
\end{equation}
The distance in action is $\delta=c_2\mu[\ln(1/\mu)+1+4\ln2](1+O(\mu))$ with $c_2=\sqrt{\kappa-1}/(2\pi\kappa)$, so that at leading order
\begin{equation}
\delta\simeq c_2\,\mu\ln(1/\mu) .
\label{eq:sepdelta}
\end{equation}
The two logarithms differ by $\ln(1/\mu)-\ln(1/\delta)=\ln\ln(1/\delta)+O(1)$, so at leading order we invert Eq.~(\ref{eq:sepdelta}) as $\mu\simeq\delta/[c_2\ln(1/\delta)]$. We insert this into Eq.~(\ref{eq:sepmu}) and use $2\pi^3\sqrt\kappa\,c_2=\pi^2\sqrt{1-1/\kappa}$, which gives Eq.~(\ref{eq:sep}). The neglected difference of the two logarithms makes the relative correction to Eq.~(\ref{eq:sep}) of order $\ln\ln(1/\delta)/\ln(1/\delta)$. This slow decay explains why the exact value at $\delta=10^{-60}$ is 0.94 times the asymptote of Eq.~(\ref{eq:sep}), as quoted in Section~\ref{sec:sep}. The energy form follows from $E_s-E=\tfrac b2(1-y)\simeq\pi\omega\sqrt{1-1/\kappa}\;\delta/\ln(1/\delta)$.

The motion near the saddles confirms this relation. The saddles have the Lyapunov exponent $\lambda_L=\omega\sqrt{1-1/\kappa}$, so the constant $\pi\omega\sqrt{1-1/\kappa}$ equals $\pi\lambda_L$. An orbit near the separatrix passes two saddles per period, so its period is $(2/\lambda_L)\ln[1/(E_s-E)]$ at leading order. Since $\d I/\d E$ is the period divided by $2\pi$, integration over $E$ reproduces the energy form above.

For Eq.~(\ref{eq:Ish}) we use the standard relation $\partial_{h_y}I|_E=-(2\pi)^{-1}\oint\partial_{h_y}H\,\d t$ for a family $H+h_yS_y$. The saddles lie at $S_y=h_y/b$, so the separatrix energy is $b/2+h_y^2/(2b)$ and does not change at first order. The separatrix consists of two arcs between the saddles, and $\chi$ advances by $\pi$ along each. With $\d t=\d\chi/(\omega S_y)$ the integral is $2\pi/\omega$, which gives $\partial_{h_y}I_s=-1/\omega$. For $\kappa=2.6$ and 4 the areas enclosed by the separatrix at $h_y=\pm10^{-3}b$ give $\partial_{h_y}I_s=-0.620/b$ and $-0.500/b$, the values of $-1/\omega$.

\section{The classical metric}
\label{app:metric}

We evaluate the covariance $g_{ij}$ of Section~\ref{sec:three} on the slice $(\kappa,\varphi)$ at fixed $I$ and fixed $\omega$, which involves the generators of $\kappa$ and $\varphi$. The generator of $\varphi$ is $S_y$, because $S_y$ turns the principal axes. The generator of $\kappa$ is the time integral of the fluctuation of $\partial_\kappa H$ along the orbit, with $\partial_\kappa H=\omega(\kappa S_x^2-S_z^2)/(4\kappa^{3/2})$. On the orbit of Appendix~\ref{app:heun} the combination $\kappa S_x^2-S_z^2$ equals $y(2\,\mathrm{cn}^2-1)$, and the identity $\int(\mathrm{cn}^2-\langle\mathrm{cn}^2\rangle)\,\d z=Z/m$ gives
\begin{equation}
\mathcal G_\kappa=\frac{\sqrt{1-y/\kappa}\,Z(z|m)}{2\sqrt\kappa\,(\kappa-1)} ,
\end{equation}
with $Z(z|m)$ the Jacobi zeta function. The off-diagonal component vanishes because the integrand is odd under $S_x\to-S_x$ combined with time reversal. With the orbit averages $\langle S_y\rangle=\pi\sqrt{1-y/\kappa}/(2\Kell)$ and $\langle S_y^2\rangle=(1-y/\kappa)\Eell/\Kell$ we find
\begin{equation}
g_{\kappa\kappa}=\frac{(1-y/\kappa)\,\langle Z^2\rangle}{4\kappa(\kappa-1)^2},\; g_{\varphi\varphi}=\Big(1-\frac y\kappa\Big)\left(\frac{\Eell}{\Kell}-\frac{\pi^2}{4\Kell^2}\right),\; \langle Z^2\rangle=\frac{2-m}{3}-\frac{\Eell}{\Kell}+\frac{\pi^2}{12\Kell^2}.
\end{equation}
The variance $\langle Z^2\rangle$ follows from the Fourier series of $Z$, and we checked it against quadrature to 15 digits. As $y\to0$ the metric reduces to $(I^2/8)(\d\psi^2+\sinh^2\psi\,\d(2\varphi)^2)$.

At the wall $\Kell\to\infty$, so $g_{\varphi\varphi}\to0$ and the circle $\psi=\psi_s$ has zero length. Let $s$ be the distance to the wall in this metric and $\lambda=\ln(1/s)$. Near the wall $g_{\psi\psi}=4\kappa^2g_{\kappa\kappa}\to1/[3(\kappa-1)]$ and $\partial_\psi I_s=-2/(\pi\sqrt{\kappa-1})$. At fixed $I$ the gap $\delta=I_s(\psi)-I$ is thus $\delta\simeq|\partial_\psi I_s|(\psi_s-\psi)=2\sqrt3\,s/\pi$ to first order in $\psi_s-\psi$. Appendix~\ref{app:sep} gives $\mu\simeq\delta/(c_2\lambda)$, so that $\Kell\simeq\lambda/2$ and $g_{\varphi\varphi}\simeq2(1-1/\kappa)/\lambda$. Thus $\sqrt{g_{\varphi\varphi}}\propto\lambda^{-1/2}$. For the metric $\d s^2+g_{\varphi\varphi}\d\varphi^2$ the Gaussian curvature is $-\partial_s^2\sqrt{g_{\varphi\varphi}}/\sqrt{g_{\varphi\varphi}}$. With $\partial_s\lambda=-1/s$ we find $\partial_s^2\lambda^{-1/2}=-\lambda^{-3/2}/(2s^2)+O(\lambda^{-5/2}/s^2)$, so that at leading order $K_G\simeq1/(2s^2\lambda)$. The Hannay 2-form is $W=\partial_\psi(\Delta\Theta/\pi)\,\d\psi\wedge\d\varphi$, and Eq.~(\ref{eq:sep}) with $\partial_\psi\delta=\partial_\psi I_s$ gives its value near the wall. We divide it by the area form of $g$, which is $\sqrt{g_{\psi\psi}g_{\varphi\varphi}}\,\d\psi\wedge\d\varphi$, and find the ratio $\pi^2/(2\sqrt6\,s^2\lambda^{3/2})$. The relative corrections are of order $\ln\lambda/\lambda$.

\section{Expansion in the action and the factor 3}
\label{app:three}

\subsection{Expansion in the action}
\label{app:series}

The closed forms of Appendices~\ref{app:heun} and \ref{app:metric} become explicit series near the bottom of the well. The Heun solution has the Frobenius series $v=1+v_1y+v_2y^2+O(y^3)$ with $v_1=(1+\kappa)/(4\kappa)$ and $v_2=[9(1+\kappa)^2-12\kappa]/(64\kappa^2)$. We insert this series into $I=\int_0^yv(\tilde y)\,\d\tilde y/(2\sqrt\kappa)$ and invert it, which gives
\begin{equation}
E(I)=\omega\left(I-\tfrac12\cosh\psi\,I^2-\tfrac14\sinh^2\psi\,I^3\right)+O(I^4),
\label{eq:Eseries}
\end{equation}
and Eq.~(\ref{eq:Sy}) gives $\langle S_y\rangle=1-I\cosh\psi-\tfrac34I^2\sinh^2\psi+O(I^3)$. We define the Hannay potential $\Phi$ by $\Delta\Theta=\pi(\Phi-1)$, so that $W=\tfrac12\d\Phi\wedge\d(2\varphi)$. Its expansion $\Phi=\cosh\psi+\tfrac32I\sinh^2\psi+O(I^2)$ has the $\psi$ derivative $\sinh\psi\,(1+3I\cosh\psi)$. This derivative is $\sinh\psi$ times the first-order result $\DW=1+3I\cosh\psi$.

For the metric, the expansions in $I$ of the closed forms of Appendix~\ref{app:metric} give both components the same relative correction $1+I\cosh\psi$. The metric $g=\tfrac{I^2}{8}(1+I\cosh\psi)\,g_{H^2}+O(I^4)$ is thus conformal to the hyperbolic metric $g_{H^2}$ with the factor $e^{2\sigma}$ and $\sigma=\tfrac12I\cosh\psi$. Since $\Delta_{H^2}\cosh\psi=2\cosh\psi$, the curvature form of the classical metric is that of $g_{H^2}$ times the factor $1+\Delta_{H^2}\sigma=1+I\cosh\psi$. This factor is $\Dg$ in Eq.~(\ref{eq:three}) to first order in $I$. We obtained these coefficients in exact arithmetic and confirmed them numerically at 60 digits for $\kappa=2,3,4,5$ and 9. The second-order coefficients of Eq.~(\ref{eq:three}) follow in exact arithmetic from the same closed forms. The coefficient of $\DW$ uses the Frobenius series through $y^3$ in Eq.~(\ref{eq:DWclosed}), and that of $\Dg$ uses the metric components through second order in $I$. We confirmed them by extrapolating $(\DW-1-3I\cosh\psi)/I^2$ and $(\Dg-1-I\cosh\psi)/I^2$ to $I\to0$ at $\kappa=2.6$ and 4. The same closed forms give the third-order coefficients $\tfrac{15}{4}\cosh\psi\,(11\cosh^2\psi-7)$ for $\DW$ and $\tfrac18\cosh\psi\,(83\cosh^2\psi-52)$ for $\Dg$. In Legendre polynomials of $\cosh\psi$ they are $\tfrac{33}{2}P_3-\tfrac32P_1$ and $\tfrac{83}{20}P_3-\tfrac{11}{40}P_1$. An extrapolation of the closed forms at $\kappa=2.6$ and 4 reproduces both coefficients to a relative accuracy of $10^{-5}$.

\subsection{Origin of the factor 3}

To find the cause of the factor 3 we trace it in a chart where the nonlinearity is a small correction to the linear theory. The equal-area map of Section~\ref{sec:three} brings $h=\kappa S_x^2+S_z^2=2E/b$ to $h=Q(1-\varepsilon Q_0)$. Here $Q=\kappa q^2+p^2$ is the linear form, $Q_0=q^2+p^2$ and $\varepsilon=1/4$. For a spin $j$ the same map gives $\varepsilon=1/(4j)$, and for the hyperboloid of $SU(1,1)$ at Bargmann index $k$ it gives $\varepsilon=-1/(4k)$. Since the loop generator is $S_y=1-Q_0/2$, Appendix~\ref{app:loop} gives $\Delta\Theta=\pi(\Phi-1)$ with $\Phi=\tfrac12\partial_I\langle Q_0\rangle_h$. On a torus of the linear form at action $I$ the averages are $\langle Q_0\rangle=2I\cosh\psi$ and $\mathrm{Var}(Q_0)=2I^2\sinh^2\psi$. The linear flow of $Q$ has frequency $2\sqrt\kappa$ in the time conjugate to $h$, so $h$ takes the value $2\sqrt\kappa\,I+O(I^2)$ on a torus.

At first order in $\varepsilon$ the nonlinearity changes both the tori and the speed of the flow on them. On the torus where $h=h_*$ the relation $Q(1-\varepsilon Q_0)=h_*$ gives $Q-\varepsilon h_*\,Q_0=h_*+O(\varepsilon^2)$. The tori of $h$ are thus the tori of the linear form $Q_{h_*}=(\kappa-\varepsilon h_*)q^2+(1-\varepsilon h_*)p^2$. The rapidity $\psi'$ of this form obeys $\cosh\psi'=\cosh\psi+(\varepsilon h_*/\sqrt\kappa)\sinh^2\psi=\cosh\psi+2\varepsilon I\sinh^2\psi$. The flow of $h$ is the flow of $Q_{h_*}$ slowed by the factor $1-\varepsilon Q_0$, which changes time averages to $\langle f\rangle_h=\langle f\rangle_{Q_{h_*}}+\varepsilon\,\mathrm{Cov}(f,Q_0)$. We combine the two effects in the mean of the loop generator and find
\begin{equation}
\langle Q_0\rangle_h=2I\cosh\psi'+\varepsilon\,\mathrm{Var}(Q_0)=2I\cosh\psi+4\varepsilon I^2\sinh^2\psi+2\varepsilon I^2\sinh^2\psi ,
\end{equation}
and the potential is $\Phi=\tfrac12\partial_I\langle Q_0\rangle_h=\cosh\psi+6\varepsilon I\sinh^2\psi$. The shift of the tori contributes $2\varepsilon I\sinh^2\psi$ to $\Phi$ at fixed $I$ and the same amount again through the $I$ dependence of the shift. The slowing of the flow contributes the remaining $2\varepsilon I\sinh^2\psi$. The potential gives $\DW-1=12\varepsilon I\cosh\psi$, which at $\varepsilon=1/4$ is the series result $3I\cosh\psi$.

We next ask why the metric does not receive the same three contributions and find that it receives the shift of the tori only once. Its deformation generators obey $\nu\,\partial_\Theta\mathcal G_i=\partial_ih-\langle\partial_ih\rangle$ along the angle variable $\Theta$. We normalize them to zero mean, so that $g_{ij}=\langle\mathcal G_i\mathcal G_j\rangle$ agrees with the covariance of Section~\ref{sec:three}. Because $Q_0$ does not depend on the parameters, $\partial_ih=(\partial_iQ)(1-\varepsilon Q_0)$ and the slowing factor cancels in $\partial_ih\,\d\Theta$. The mean subtraction leaves the term $-\varepsilon\langle\partial_iQ\rangle\,(Q_0-\langle Q_0\rangle)$. At fixed action $\partial_iQ-\partial_iQ_{h_*}=\varepsilon\,(\partial_ih_*)\,Q_0$. The Hellmann--Feynman relation $\partial_ih_*=\langle\partial_iQ\rangle+O(\varepsilon)$ makes this term cancel the term left by the mean subtraction, so that $\mathcal G_i=\mathcal G_i^{\rm lin}[Q_{h_*}]+O(\varepsilon^2)$. The slowing of the flow reweights the average by $\varepsilon\,\mathrm{Cov}(\mathcal G_i\mathcal G_j,Q_0)$. This covariance vanishes because on a linear torus $\mathcal G_i\mathcal G_j$ contains the angular harmonics $0$ and $\pm4$ while $Q_0$ contains $0$ and $\pm2$. The metric is thus the pullback of the linear metric under the shift alone. The shift $\psi'-\psi=2\varepsilon I\sinh\psi$ multiplies both components of the hyperbolic metric by $(1+2\varepsilon I\cosh\psi)^2$, so that $\sigma=2\varepsilon I\cosh\psi$. As in Appendix~\ref{app:series} the curvature form gains the factor $1+\Delta_{H^2}\sigma$, which gives $\Dg-1=4\varepsilon I\cosh\psi$. The ratio of the first-order corrections is 3 for every $\varepsilon$. With $K_{\rm ps}=4\varepsilon$ this gives the result for $SU(2)$ and $SU(1,1)$ quoted in Section~\ref{sec:three}.

\section{Quantum calculations}
\label{app:quantum}

We use the operator $H_q$ of Section~\ref{sec:sep}. The rotation by $\pi$ about the $S_z$ axis splits the Hilbert space into two parity sectors. In each sector $H_q$ is tridiagonal in the basis of $J_z$. We diagonalize each sector in double precision with the LAPACK solver for selected eigenpairs of a symmetric tridiagonal matrix (scipy.linalg.eigh\_tridiagonal). For the scans near the separatrix, which reach $j=204800$, we compute only the eigenpairs in an index window at the separatrix energy and locate this window by a Sturm count. Near the linear cone the relevant doublets are the lowest levels of each sector.

Below $jE_s$ the librating states form doublets whose two members have opposite parity. The combinations $|n,\pm\rangle$ localized near $\pm S_y$ are eigenstates of the loop operator $\mathcal R_y(\pi)$ restricted to the doublet, because that operator is proportional to the identity on the doublet. The eigenvalue of $\mathcal R_y(\pi)$ on the doublet alternates in sign with $n$, which produces the term $-\pi$ in Eq.~(\ref{eq:DTq}). With $|n(\varphi)\rangle=e^{-i\varphi J_y}|n,+\rangle$ the Berry phase over the loop is $\gamma^{\rm B}_n=i\oint\langle n|\d n\rangle=\pi\langle J_y\rangle_n$. Since $J_y$ connects the two parity sectors, $\langle J_y\rangle_n$ equals the modulus of the matrix element of $J_y$ between the two parity eigenstates of the doublet. Berry's semiclassical relation $\Delta\Theta=-\partial\gamma^{\rm B}_n/\partial n$ \cite{berry1985} gives Eq.~(\ref{eq:DTq}) when we replace $\partial/\partial n$ by the difference between $n+1$ and $n$ and add the term $-\pi$ from the alternating sign. In the bulk Eq.~(\ref{eq:DTq}) agrees with the classical result at the midpoint action to $O(1/j^2)$. For $\kappa=2.6$ and 4 at $I$ from 0.1 to 0.3 the deviation falls by a factor between 3.9 and 4.3 with each doubling of $j$ from 100 to 3200.

To resolve the maxima near the linear cone we hold $\Lambda=(j+\tfrac12)^2(T-R)/(T+R)$ fixed. For the low doublets $J_x$ is of order 1, so $J_z^2\simeq(j+\tfrac12)^2\cos^2\theta$ and $H_q\simeq(\kappa/2j)(J_x^2+\Lambda\cos^2\theta)$ with $\Lambda=(j+\tfrac12)^2/\kappa$. In this limit the low doublets of $H_q$ thus reduce to the eigenstates of the pendulum $H_{\rm p}=J_x^2+\Lambda\cos^2\theta$ of Section~\ref{sec:geometry}. For $\Lambda\le100$ the data for $j=50$ and 800 collapse onto the pendulum curves with maximal deviations $4.7\times10^{-3}$ and $1.9\times10^{-5}$ at the plotted points of Fig.~\ref{fig:geometry}(b). The ratio of the unrounded deviations is 241, close to $(800.5/50.5)^2=251$ and consistent with a scaling as $1/j^2$. For each $n$ we fitted the maximum of $\Delta\Theta_q$ over $j=50$ to $12800$ with the form $M_n^*(j+\tfrac12)+b_n+c_n/j$. This fit gives the maxima $M_n^*$ quoted in Section~\ref{sec:geometry}, and its rms residuals are $3\times10^{-5}$ to $4\times10^{-5}$. The fitted slopes agree to seven digits with the maxima computed directly from $H_{\rm p}$, and the intercepts $b_n$ agree with $-\pi$ to within $6\times10^{-5}$.

\section{The energy is not D-finite in the action}
\label{app:nonhol}

A function is D-finite, or holonomic, if it satisfies a linear differential equation with polynomial coefficients. D-finite functions include the algebraic functions, the complete elliptic integrals and the solutions of the hypergeometric and Heun equations. They are closed under sums, products and algebraic substitutions \cite{stanley1980,lipshitz1989}. The action $I(E)$ is D-finite, since $\d I/\d E$ is given by Eq.~(\ref{eq:v}). Here we outline the proof of Theorem~\ref{thm:nonhol} of Section~\ref{sec:exact}.

\begin{table}[ht]
\caption{Two functions that satisfy linear differential equations with polynomial coefficients, and their inverses, which satisfy only nonlinear ones. For the top $y=2E/b$ and $u=\d I/\d y$.}
\label{tab:dfinite}
\begin{tabular}{@{}lll@{}}
\toprule
 & D-finite function & Inverse, not D-finite\\
\midrule
Tangent & $f=\arctan x$, $(1+x^2)f''+2xf'=0$ & $f=\tan x$, $f'=1+f^2$\\
Top & $I(y)$, $u$ obeys Eq.~(\ref{eq:heunstd}) & $y(I)$, Eq.~(\ref{eq:ode3})\\
\bottomrule
\end{tabular}
\end{table}

The obstruction is the separatrix, near which $E_s-E\simeq\pi\omega\sqrt{1-1/\kappa}\;\delta/\ln(1/\delta)$. With $\mu=1-m$ and $\delta=I_s-I$ the expansion of $\Kell$ at $m=1$ gives $\delta=\int_0^\mu[F_1(\mu')\ln(1/\mu')+F_2(\mu')]\,\d\mu'$ with $F_1,F_2$ holomorphic near $\mu'=0$ and $F_1(0)>0$. The energy is a holomorphic and nonconstant function of $\mu$, so it suffices to show that the composition of such a function with the inverse of $\mu\mapsto\delta$ is not D-finite. By analytic continuation an operator that annihilates $E(I)$ on one interval annihilates it on $(0,I_s)$, so we work near $\delta=0$.

We suppose that a nonzero operator $L$ with polynomial coefficients annihilates this composition and derive a contradiction. After we subtract the constant $E_s$, the energy as a function of $\mu$ vanishes at $\mu=0$ to an order $q\ge1$. With $N$ the order of $L$, we write it in the Euler form $\delta^NL=\sum_i\delta^iP_i(\theta_\delta)$ with polynomials $P_i$ and $\theta_\delta=\delta\,\d/\d\delta$. In the variable $\mu$ the operator $\theta_\delta$ acts as $\mu\,\d/\d\mu$ multiplied by $\delta/(\mu\,\d\delta/\d\mu)=1+1/w+O(\mu)$, where $w=\ln(1/\mu)+F_2(0)/F_1(0)$. Let $f$ be a Laurent polynomial in $w$. On functions of the form $\mu^qf(w)$ the leading action of $\theta_\delta$ is the operator $\mathcal T_qf=(1+w^{-1})(qf-\d f/\d w)$. Let $P$ be any nonzero polynomial and $k_P$ the order of its zero at $q$. Expanding $P$ about $q$, we find that $P(\mathcal T_q)1$ has a nonzero term $w^{-k_P}$. Let $i_0$ be the smallest $i$ with $P_i\neq0$. The term $\delta^{i_0}P_{i_0}(\theta_\delta)$ applied to the composition then carries the lowest power of $\mu$, and its leading part is a positive power of $\mu$ times a nonzero Laurent polynomial in $w$. This part does not vanish, in contradiction with the assumption that $L$ annihilates the composition. With the closure properties we obtain the second statement. The argument needs no information about the type of singularity of $L$ at $I_s$ and does not use the structure theorems for linear differential equations \cite{wasow1965,flajolet2005}. The Supplementary Material gives the complete proof. The argument uses only the logarithmic form of $\d\delta/\d\mu$, and in this generality it is Theorem~\ref{thm:general}. A formal version of the proof of the first statement in the proof assistant Lean~4 is provided as supplementary data. It takes the logarithmic expansion of $\mathsf K$ near $m=1$ as an explicit hypothesis, since the Lean mathematical library contains no complete elliptic integrals. The formal proof of Theorem~\ref{thm:general} needs no such hypothesis.

The nonlinear Eq.~(\ref{eq:ode3}) makes $E(I)$ differentially algebraic. With $y'=1/u(y)$ the left side of Eq.~(\ref{eq:ode3}) becomes the left side of Eq.~(\ref{eq:heunode}) divided by $u^5$. Every term carries four derivatives, so the equation is invariant under $I\to\lambda_1I+\lambda_0$. The combination $y''/y'^2=-\d\ln u/\d y$ satisfies a Riccati equation in $y$, and Eq.~(\ref{eq:ode3}) is that Riccati equation followed by two quadratures. The general solution is the inverse of $I=\int(A_1u_1+A_2u_2)\,\d y$, with $u_{1,2}$ two independent solutions of the Heun equation. At a zero $y_0$ of $A_1u_1+A_2u_2$ the inverse has the form $y-y_0\propto(I-I_0)^{1/2}$, and $y_0$ depends on $A_1/A_2$. A singularity of a solution is movable when its position depends on the initial data. An equation has the Painlev\'e property when every movable singularity of its solutions is a pole. The general solution has movable square-root branch points, so Eq.~(\ref{eq:ode3}) does not have the Painlev\'e property.

\bibliographystyle{unsrtnat}\bibliography{refs}

\end{document}

\articletype{Supplementary material}

\title{Supplementary material for ``The Hannay angle of a nonlinear spin diverges at the excited-state quantum phase transition''}

\author{Chon-Fai Kam$^{1,2,*}$ and En-Jui Kuo$^{3}$}

\affil{$^1$Dipartimento di Fisica e Chimica ``Emilio Segr\`e'', Universit\`a degli Studi di Palermo, Via Archirafi 36, I-90123 Palermo, Italy}
\affil{$^2$DSIMB, Inserm, BIGR U1134, Universit\'e Paris Cit\'e and Universit\'e de La R\'eunion, 75015 Paris, France}
\affil{$^3$Department of Electrophysics, National Yang Ming Chiao Tung University, Hsinchu, Taiwan, R.O.C.}
\affil{$^*$Author to whom any correspondence should be addressed.}
\email{dubussygauss@gmail.com (C.-F. Kam), kuoenjui@nycu.edu.tw (E.-J. Kuo)}

\begin{abstract}
This supplement proves that the energy of the generalized top, as a function of its action, satisfies no linear differential equation with polynomial coefficients (Theorem~1 in Section~3 of the main text). It proves the general statement for periods with a logarithmic divergence (Theorem~2). It adds the same argument for the pendulum and a direct numerical search. It shows that the period has this logarithmic form at every compact separatrix through nondegenerate saddles of a real-analytic Hamiltonian with one degree of freedom.
\end{abstract}

\section*{Overview}

Theorem~1 in Section~3 of the main text states that the energy \(E(I)\) of the generalized top satisfies no linear differential equation with polynomial coefficients on any interval of actions. A function that satisfies such an equation is called D-finite (or holonomic) \cite{stanley1980}, with the precise definition in Eq.~(\ref{eq:Dfinite}). Sums, products, integrals and algebraic substitutions of D-finite functions are again D-finite. The D-finite functions include the algebraic functions as well as the hypergeometric and Heun functions. The period is a hypergeometric function of the energy [Eq.~(23) of the main text], and the action is its integral, so the action is a D-finite function of the energy. We might thus expect the inverse function \(E(I)\) to be D-finite too. We prove that it is not, so \(E(I)\) has no representation by D-finite special functions such as the Heun or hypergeometric functions. The main text thus computes the Hannay angle in energy. The angle is fixed by the anharmonicity \(E''(I)=d\nu/dI\), the change of the precession frequency with the action. The chain rule gives the anharmonicity from the orbit frequency as a function of the energy.

D-finiteness is lost in the inversion at the separatrix. The period of the separatrix is infinite, so the action approaches its separatrix value \(I_s\) with a logarithm. The distance in action behaves as \(\delta=I_s-I\simeq c_2\,\mu\ln(1/\mu)\) with the constant \(c_2>0\) of Eq.~(\ref{eq:gap}). Here \(\mu=1-m\) is the complement of the elliptic parameter \(m\) of Eq.~(\ref{eq:u}), and near the separatrix it is proportional to the distance in energy. Inverting, we get \(\mu\simeq\delta/[c_2\ln(1/\delta)]\), so the energy depends on the distance in action through the reciprocal of a logarithm. A linear equation with polynomial coefficients cannot produce this dependence. Near \(\delta=0\) it relates finitely many scaling derivatives \(\delta\,d/d\delta\) of its solution. The scaling derivative maps a power of \(\delta\) times powers of \(\ln\delta\) to functions of the same kind, and finitely many of them close up. On \(\delta/\ln(1/\delta)\) each scaling derivative creates a new power of \(1/\ln(1/\delta)\), and we show in Section~S3 that no finite combination of them cancels. In Section~S4 we turn this into a contradiction with any annihilating operator. Our argument works at the single point \(I=I_s\) and needs no information about the singularity type of the equation there. It thus avoids the structure theorem for linear equations \cite{wasow1965}, on which Flajolet, Gerhold and Salvy base their non-D-finiteness proofs \cite{flajolet2005}.

We write the action as an integral of the period in Section~S1 and recall in Section~S2 which operations preserve D-finiteness. In Sections~S3 and S4 we prove that an action of this logarithmic type has no D-finite inverse. The top and the pendulum have such an action (Sections~S5 and S6), and a direct numerical search closes Section~S6. Section~S7 derives the logarithmic period at nondegenerate saddles of an analytic Hamiltonian. Section~S8 describes the formal proof in Lean.

Equation and section numbers without the prefix S refer to the main text. Some symbols of this supplement have local meanings unrelated to the main text. The ring \(\mathcal A(J)\) of Section~S1 and the function \(\Phi\) of Section~S2 are not the Hannay connection and the Hannay potential, and neither are the functions \(\Phi_i\) of Section~S5. The small variable \(s\) and the integer \(q\) of Section~S3 are local. So are the symbols \(\Lambda\) and \(\varphi\) and the functions \(N\), \(X\) and \(Y\) defined there. The ring \(\mathcal R\) of Section~S3 is not a rotation of the main text, and the interval \(J\) is not a spin operator. The functions \(\alpha\), \(\beta\) and \(\rho\) of Section~S4 are local as well. The same holds for its integrand \(\tau\) and inverse \(\sigma\) and for its operator \(\Theta\) and function \(Z\). The map \(T_q\) of Section~S3 and the period \(T\) of Sections~S6 and S7 are unrelated to the \(T\) of the main text. The coordinates \(\xi\) and \(\eta\) of Section~S7 are local, and so are its product \(\zeta\), its functions \(h_j\) and \(\zeta_j\) and its numbers \(n_j\), \(\lambda_j\) and \(\varrho\). In Sections~S2 and S5 the letters \(A\) and \(A_i\) denote algebraic prefactors, and from Section~S3 on \(A\) is also the coefficient of the logarithm. The letters \(c\), \(k\) and \(n\) are defined where they occur, as are the coefficients \(\gamma_{k,a}\) of Section~S4 and the number \(N\) of terms in Section~S5. Besides indices and constants, \(k\) is the elliptic modulus in Sections~S5 and S6 and \(n\) is a holomorphic function in Section~S3. Appendix~G of the main text writes \(F_1\) and \(F_2\) for the functions \(A\) and \(B\) of Section~S3. It writes \(\mathcal T_q\) for the map \(T_q\) and \(f\) for the Laurent polynomial \(\varphi\). The holomorphic function \(f\) of Sections~S4 to S6 gives the energy as a function of \(s\), and Appendix~G leaves it unnamed. The Euler form \(\delta^NL=\sum_i\delta^iP_i(\theta_\delta)\) of Appendix~G is Eq.~(\ref{eq:euler}) with the order \(n\) of \(L\) in place of \(N\). Appendix~G writes \(i\) and \(i_0\) for the indices \(a\) and \(a_0\) of Section~S4 and \(k_P\) for the order \(k\) of Section~S3.

\section{The energy as a function of the action}\label{sec:setting}

The infinite period of the separatrix puts a logarithm into the action, and the argument rests on this logarithm. We thus write the action as an integral of the period.

We work in the principal frame, where Eq.~(1) of the main text reads \(H=\tfrac12(aS_x^2+bS_z^2)\) with \(a>b>0\) for the unit spin \(\mathbf S=(S_x,S_y,S_z)\). We write \(\kappa=a/b>1\) and \(r=1/\kappa\), and \(\omega=\sqrt{ab}\) is the frequency of small oscillations. Orbits around \(+S_y\) have energies \(0<E<b/2\). We measure their energy by \(y=2E/b\), which runs from 0 at the minimum to 1 at the separatrix. The action is the area enclosed by an orbit divided by \(2\pi\). Its derivative with respect to \(y\) is proportional to the period,
\begin{equation}\label{eq:u}
u(y)\equiv\frac{dI}{dy}=\frac{b}{2\nu}=\frac{v(y)}{2\sqrt\kappa},\qquad v(y)=\Big(1-\frac y\kappa\Big)^{-1/2}\frac2\pi \mathsf K\big(m(y)\big),\qquad m(y)=\frac{y(\kappa-1)}{\kappa-y},
\end{equation}
where \(\nu\) is the orbit frequency and \(v=\omega/\nu\) is the quantity of Eq.~(23) of the main text. Here \(\mathsf K(m)=\int_0^{\pi/2}(1-m\sin^2\vartheta)^{-1/2}d\vartheta\) is the complete elliptic integral of the first kind in the parameter convention. The action and its value at the separatrix are integrals of \(u\),
\begin{equation}\label{eq:I}
I(y)=\int_0^y u(y')\,dy',\qquad I_s=\int_0^1 u(y')\,dy' .
\end{equation}

At the separatrix \(m\to1\) and \(\mathsf K\) diverges logarithmically. The period becomes infinite while the enclosed area stays finite. We show in Section~S5 that \(I_s\) is finite.

Since \(u>0\) is real-analytic on \((0,1)\), the action is a real-analytic increasing bijection \((0,1)\to(0,I_s)\) with a real-analytic inverse \(y(I)\). The energy as a function of the action is \(E(I)=\tfrac b2\,y(I)\).

For a nonempty open interval \(J\subset\mathbb R\) the symbol \(\mathcal A(J)\) denotes the ring of complex-valued real-analytic functions on \(J\). A function \(\phi\in\mathcal A(J)\) is D-finite on \(J\) if there are \(n\ge0\) and polynomials \(p_0,\dots,p_n\in\mathbb C[x]\) with \(p_n\neq0\) such that
\begin{equation}\label{eq:Dfinite}
\sum_{k=0}^n p_k(x)\phi^{(k)}(x)=0\quad\text{for all }x\in J .
\end{equation}
The action \(I(y)\) is D-finite on \((0,1)\), since \(u\) is an algebraic factor times \({}_2F_1(\frac12,\frac12;1;\cdot)\) of an algebraic argument. We prove that its inverse \(y(I)\) is D-finite on no nonempty open subinterval \(J\subset(0,I_s)\), and neither is \(E(I)\). In Section~S5 we also derive the consequences stated in Theorem~1 of the main text.

\section{Closure properties of D-finite functions}\label{sec:facts}

The proof replaces the action by its distance \(\delta\) from \(I_s\), and it carries a statement on one interval of actions to the whole range \((0,I_s)\). These steps must neither create nor destroy D-finiteness. The reduction to \(f(0)=0\) in Section~S4 and the consequences in Section~S5 also need sums, products and algebraic substitutions. For power series we use the standard results \cite{stanley1980,lipshitz1989}. The same proofs hold in the field of fractions of \(\mathcal A(J)\). There a function is D-finite if and only if its derivatives span a finite-dimensional vector space over \(\mathbb C(x)\).

Sums and products of functions D-finite on \(J\) are D-finite on \(J\), and constants are D-finite. A function \(\phi\in\mathcal A(J)\) is D-finite on \(J\) if it satisfies \(\sum_{k=0}^n a_k\phi^{(k)}=0\) with algebraic \(a_k\in\mathcal A(J)\) and \(a_n\not\equiv0\). We take \(\Phi\) holomorphic on an open set \(U\subset\mathbb C\) and annihilated there by a nonzero linear differential operator with polynomial coefficients. Algebraic substitution preserves D-finiteness, so the function \(A\cdot(\Phi\circ g)\) is D-finite on \(J\) for algebraic \(g,A\in\mathcal A(J)\) with \(g(J)\subset U\).

Two properties of functions on an interval let us pass from a subinterval to the whole interval and from the action to its distance from \(I_s\). Continuation states that \(L\phi=0\) on a nonempty open subinterval \(J'\subset J\) implies \(L\phi=0\) on \(J\), for any linear operator \(L\) with polynomial coefficients. The function \(L\phi\) is real-analytic on \(J\) and vanishes on \(J'\), so it vanishes on \(J\) by the identity theorem. Reflection states that \(\phi_c(t)=\phi(c-t)\) is D-finite on \(c-J\) if and only if \(\phi\) is D-finite on \(J\). This follows from \(\phi_c^{(k)}(t)=(-1)^k\phi^{(k)}(c-t)\), which turns \(\sum_kp_k(x)\phi^{(k)}(x)=0\) into \(\sum_k(-1)^kp_k(c-t)\phi_c^{(k)}(t)=0\) with a nonzero leading coefficient.

\section{Leading terms near a logarithmic singularity}\label{sec:ring}

Near the separatrix the energy depends on \(\delta\) through \(\mu\simeq\delta/[c_2\ln(1/\delta)]\). To show that no operator annihilates it, we apply a hypothetical annihilating operator and follow the leading behavior of the result as the small variable \(s\) tends to zero. In Section~S5 this variable is \(\mu\). Every function that then appears is built from powers of \(s\), from convergent power series in \(s\) and from \(\ln(1/s)\). We compute their leading terms with the rules below.

The logarithmic singularity enters through two functions \(A\) and \(B\). Both are holomorphic on the disk \(|s|<s_0\) with \(s_0\in(0,1)\) and real on \((-s_0,s_0)\), and \(A_0\equiv A(0)>0\). In Section~S5 they are the coefficients of the logarithmic and the regular part of the period. With \(B_0\equiv B(0)\) and \(\hat b\equiv B_0/A_0\) we define for \(s\in(0,s_0)\)
\begin{equation}\label{eq:Lambda}
\Lambda=\ln(1/s),\qquad D=B(s)+A(s)\Lambda,\qquad D_0=B_0+A_0\Lambda,\qquad w=\Lambda+\hat b=D_0/A_0 .
\end{equation}
The function \(D\) is the integrand \(\tau\) of Section~S4, and \(w\) is a shifted logarithm. We shrink the interval so that \(D\), \(D_0\) and \(w\) are all comparable to \(\Lambda\). We choose \(s_1\in(0,s_0)\) so small that \(|A(s)-A_0|\le A_0/4\), \(|B(s)|\le|B_0|+1\) and \(\Lambda\ge\max\{1,\,4(|B_0|+1)/A_0,\,2|\hat b|\}\) on \((0,s_1)\). On this interval \(D\), \(D_0\) and \(w\) obey
\begin{equation}\label{eq:bounds}
D\ge\tfrac34A_0\Lambda-(|B_0|+1)\ge\tfrac12A_0\Lambda,\qquad D_0\ge A_0\Lambda-|B_0|\ge\tfrac12A_0\Lambda,\qquad \tfrac12\Lambda\le w\le2\Lambda.
\end{equation}

The set \(\mathcal O\) holds the functions holomorphic on \(|s|<s_0\), regarded as functions on \((0,s_1)\). The set \(\mathcal P\) holds the polynomials \(\sum_{l=0}^Mn_l(s)\Lambda^l\) in \(\Lambda\) with \(M\ge0\) and coefficients \(n_l\in\mathcal O\). With the denominators \(D\) and \(D_0\) allowed we obtain
\begin{equation}\label{eq:R}
\begin{gathered}
\mathcal R=\Big\{\frac{N}{D^jD_0^i}:N\in\mathcal P,\ i,j\ge0\Big\},\qquad F^q=\{s^qX:X\in\mathcal R\}\quad(q=0,1,2,\dots),\\
\mathbb K=\mathbb C[w,w^{-1}] .
\end{gathered}
\end{equation}
The set \(F^q\) collects the elements of \(\mathcal R\) that carry a factor \(s^q\). The Laurent polynomials in \(\mathbb K\) are the possible leading coefficients, and each \(\varphi\in\mathbb K\) is regarded as the function \(s\mapsto\varphi(w(s))\) on \((0,s_1)\). We write \(X\equiv Y\pmod{F^q}\) when \(X-Y\in F^q\), \(\theta_s=s\,d/ds\) for the scaling derivative and \(\varphi'=d\varphi/dw\). A congruence \(X\equiv s^q\varphi\pmod{F^{q+1}}\) with \(\varphi\in\mathbb K\) says that \(s^q\varphi\) is the leading term of \(X\).

\paragraph{Closure under the scaling derivative.} The equation of Section~S4 applies sums, products and scaling derivatives to the energy, so we need \(\mathcal R\) to be closed under these operations. By (\ref{eq:bounds}) the denominators \(D\) and \(D_0\) do not vanish on \((0,s_1)\), so the elements of \(\mathcal R\) are real-analytic there. The set \(\mathcal P\) is closed under sums and products, and \(D,D_0\in\mathcal P\). A sum of two elements of \(\mathcal R\) thus takes the form
\begin{equation}
\frac{N}{D^jD_0^i}+\frac{N_1}{D^{j_1}D_0^{i_1}}=\frac{ND^{\bar\jmath-j}D_0^{\bar\imath-i}+N_1D^{\bar\jmath-j_1}D_0^{\bar\imath-i_1}}{D^{\bar\jmath}D_0^{\bar\imath}}\quad(\bar\jmath=\max(j,j_1),\ \bar\imath=\max(i,i_1))
\end{equation}
and lies in \(\mathcal R\), as do products. Further \(\mathcal O\subset\mathcal P\subset\mathcal R\). Since \(w=D_0/A_0\in\mathcal P\) and \(w^{-1}=A_0/D_0\in\mathcal R\), we have \(\mathbb K\subset\mathcal R\). For \(n\in\mathcal O\) the function \(s\,n'(s)\) is again in \(\mathcal O\), and \(\theta_s\Lambda=-1\). Thus \(\theta_s(n\Lambda^l)=(s n')\Lambda^l-l\,n\Lambda^{l-1}\in\mathcal P\), so \(\theta_s\mathcal P\subset\mathcal P\). In particular \(\theta_sD\in\mathcal P\) and \(\theta_sD_0=-A_0\). The quotient rule gives
\begin{equation}
\theta_s\frac{N}{D^jD_0^i}=\frac{\theta_sN}{D^jD_0^i}-\frac{jN\,\theta_sD}{D^{j+1}D_0^i}+\frac{iA_0N}{D^jD_0^{i+1}}\in\mathcal R .
\end{equation}
The sets \(F^q\) form a filtration of \(\mathcal R\), which means a sequence of subsets each contained in the one before. The filtration and its behavior under products and the scaling derivative are summarized by
\begin{equation}\label{eq:filt}
F^qF^{q'}\subset F^{q+q'},\qquad F^{q+1}\subset F^q,\qquad \theta_sF^q\subset F^q.
\end{equation}
These follow from \(s^qX\cdot s^{q'}X'=s^{q+q'}XX'\), from \(s^{q+1}X=s^q(sX)\) with \(sX\in\mathcal R\), and from \(\theta_s(s^qX)=s^q(qX+\theta_sX)\in F^q\). Each \(F^q\) is closed under addition and under multiplication by constants.

\paragraph{Growth bound.} The contradiction of Section~S4 needs the remainder of a leading term to be small, so we bound the elements of \(\mathcal R\) by powers of the logarithm. We take an element \(X=N/(D^jD_0^i)\) with \(N=\sum_{l\le M}n_l\Lambda^l\). Each \(n_l\) is continuous on \([0,s_1]\) because \(s_1<s_0\), so \(|n_l|\le c\) there. Since \(\Lambda\ge1\), \(|N|\le(M+1)c\,\Lambda^M\). By (\ref{eq:bounds}), \(|D|,|D_0|\ge\tfrac12A_0\Lambda\ge\tfrac12A_0\). These bounds combine into
\begin{equation}\label{eq:growth}
|X(s)|\le c_X\Lambda(s)^{M_X},\qquad c_X=(M+1)c\,(2/A_0)^{i+j},\quad M_X=M .
\end{equation}

\paragraph{Nonvanishing.} In Section~S4 a function with a nonzero leading term would have to vanish identically. We show that a nonzero leading term keeps a function away from zero. A function \(X\equiv s^q\varphi\pmod{F^{q+1}}\) with \(0\ne\varphi\in\mathbb K\) has the form \(X=s^q(\varphi+sY)\) with \(Y\in\mathcal R\). We expand \(\varphi=\sum_{l=l_1}^{l_2}\varphi_lw^l\) with \(\varphi_{l_2}\ne0\). As \(s\to0^+\), \(w\to\infty\), so \(|\varphi(w)|\ge\tfrac12|\varphi_{l_2}|w^{l_2}\) for small \(s\). By (\ref{eq:bounds}), \(w^{-l_2}\le2^{|l_2|}\Lambda^{|l_2|}\). With (\ref{eq:growth}),
\begin{equation}\label{eq:lead}
\Big|\frac{X}{s^q\varphi}-1\Big|=\frac{s|Y|}{|\varphi|}\le\frac{2^{|l_2|+1}c_Y}{|\varphi_{l_2}|}\,s\,\Lambda^{M_Y+|l_2|}\longrightarrow0,
\end{equation}
because \(s(\ln(1/s))^p\to0\) for every \(p\). Thus \(X(s)/\big(s^q\varphi(w(s))\big)\to1\), and \(X(s)\ne0\) for all sufficiently small \(s>0\).

\paragraph{Products.} The operator \(\Theta\) of Section~S4 multiplies by a function \(\rho\) and the function \(Z\) carries powers of \(\delta\), so we need the leading term of a product. We take \(X\equiv s^q\varphi\pmod{F^{q+1}}\) and \(X'\equiv s^{q'}\varphi_1\pmod{F^{q'+1}}\) with \(\varphi,\varphi_1\in\mathbb K\). The function \(X'\) lies in \(F^{q'}\) because \(s^{q'}\varphi_1\in F^{q'}\) and \(F^{q'+1}\subset F^{q'}\). Then (\ref{eq:filt}) gives
\begin{equation}\label{eq:mult}
XX'-s^{q+q'}\varphi\varphi_1=(X-s^q\varphi)X'+s^q\varphi\,(X'-s^{q'}\varphi_1)\in F^{q+1}F^{q'}+F^qF^{q'+1}\subset F^{q+q'+1}.
\end{equation}

\paragraph{Scaling derivative of a leading term.} Section~S4 applies the scaling derivative \(\theta_s\) repeatedly and needs its action on a leading term. For \(X\equiv s^q\varphi\pmod{F^{q+1}}\) with \(\varphi\in\mathbb K\) the remainder stays in \(F^{q+1}\), since \(\theta_s(X-s^q\varphi)\in\theta_sF^{q+1}\subset F^{q+1}\). By the chain rule and \(\theta_sw=\theta_s\Lambda=-1\), \(\theta_s\big(s^q\varphi(w)\big)=qs^q\varphi(w)-s^q\varphi'(w)\). Thus
\begin{equation}\label{eq:thetas}
\theta_sX\equiv s^q\big(q\varphi-\varphi'\big)\pmod{F^{q+1}} .
\end{equation}

\paragraph{Polynomials in the map \(T_q\).} For an integer \(q\ge1\) we find in Section~S4 that the scaling derivative in \(\delta\) acts on leading terms through the linear map
\begin{equation}\label{eq:Tq}
T_q\varphi=\big(1+w^{-1}\big)\big(q\varphi-\varphi'\big)
\end{equation}
on \(\mathbb K\). The factor \(1+w^{-1}\) is the leading term of the ratio \(\rho=\delta/(s\,d\delta/ds)\) of Section~S4. This ratio would equal 1 for \(\delta\propto s\), and the logarithm in \(\delta\simeq s\ln(1/s)\) adds \(w^{-1}\). The contradiction of Section~S4 needs \(P(T_q)1\ne0\) for every nonzero polynomial \(P\in\mathbb C[z]\). For such a \(P\) with order of vanishing \(k\ge0\) at \(z=q\) we find
\begin{equation}\label{eq:PT}
\begin{split}
P(T_q)1={}&\frac{P^{(k)}(q)}{k!}\,q(q+1)\cdots(q+k-1)\,w^{-k}\\
&+\big(\text{a finite }\mathbb C\text{-linear combination of }w^{-l},\ l>k\big),
\end{split}
\end{equation}
and in particular \(P(T_q)1\ne0\). The proof of (\ref{eq:PT}) uses \(N_q=T_q-q\). For \(j\ge0\),
\begin{equation}
T_qw^{-j}=(1+w^{-1})\big(qw^{-j}+jw^{-j-1}\big)=qw^{-j}+(q+j)w^{-j-1}+jw^{-j-2},
\end{equation}
so \(N_qw^{-j}=(q+j)w^{-j-1}+jw^{-j-2}\). We write \(\mathbb L_l\) for the span of \(\{w^{-i}:i\ge l\}\), so that \(N_q\mathbb L_l\subset\mathbb L_{l+1}\). With \((q)_i=q(q+1)\cdots(q+i-1)\) and \((q)_0=1\) we have \(N_q^i1=(q)_iw^{-i}+\ell_i\) with \(\ell_i\in\mathbb L_{i+1}\). This holds for \(i=0\) with \(\ell_0=0\). If it holds for \(i\), then \(N_q^{i+1}1=(q)_i\big((q+i)w^{-i-1}+iw^{-i-2}\big)+N_q\ell_i\), and \(iw^{-i-2}\) and \(N_q\ell_i\) lie in \(\mathbb L_{i+2}\). The substitution \(z\mapsto T_q\) is a ring homomorphism from \(\mathbb C[z]\) to the endomorphisms of \(\mathbb K\). Writing \(P(z)=\sum_{i\ge k}c_i(z-q)^i\) with \(c_i=P^{(i)}(q)/i!\) and \(c_k\ne0\), we get \(P(T_q)=\sum_{i\ge k}c_iN_q^i\). Applied to \(1\), this gives \(P(T_q)1=c_k(q)_k w^{-k}+\big(\text{element of }\mathbb L_{k+1}\big)\). Since \(q\ge1\), \((q)_k\ne0\). The monomials \(w^{l}\) with \(l\in\mathbb Z\) are linearly independent in \(\mathbb K\), so \(P(T_q)1\ne0\).

\section{Inverses of actions with a logarithmic period}\label{sec:general}

These rules apply to any action of logarithmic type, and the top and the pendulum are two examples (Sections~S5 and S6). The functions \(A\) and \(B\) are those of Section~S3, and \(f\) is holomorphic on \(|s|<s_0\) and not constant. For \(s\in(0,s_0)\) the integrand is \(\tau(s)=A(s)\ln(1/s)+B(s)\). In Section~S5 the function \(\tau\) is proportional to the period and \(f\) gives the energy. We write \(\delta(s)\) for the integral of \(\tau\) from \(0\) to \(s\) and \(\sigma\) for its inverse. We show that \(f\circ\sigma\) is D-finite on no interval. This statement is Theorem~2 of the main text, with \(\tau=d\delta/ds\).

\paragraph{The integral of the period.} The distance in action is the integral of \(\tau\), and we compute it term by term. On \((0,s_1)\) we have \(\tau=D\ge\frac12A_0\Lambda>0\) by (\ref{eq:bounds}). For \(n\ge0\) and \(0<s<1\),
\begin{equation}\label{eq:intlog}
\int_0^st^n\ln(1/t)\,dt=\frac{s^{n+1}}{n+1}\Big(\ln\frac1s+\frac1{n+1}\Big),
\end{equation}
because the right-hand side tends to \(0\) as \(s\to0^+\) and its derivative is \(s^n\ln(1/s)+\frac{s^{n+1}}{n+1}\cdot\big(-\frac1s\big)+\frac{s^n}{n+1}=s^n\ln(1/s)\). For \(0<t<s<s_0\) we have \(\sum_n(|A_n|\ln(1/t)+|B_n|)t^n\le(\ln(1/t)+1)\sum_n(|A_n|+|B_n|)s^n\), and the right-hand side is integrable on \((0,s)\). By dominated convergence the series for \(\tau\) may be integrated term by term. With \(A(s)=\sum A_ns^n\) and \(B(s)=\sum B_ns^n\) this gives the finite integral
\begin{equation}\label{eq:delta}
\begin{gathered}
\delta(s)=\int_0^s\tau(t)\,dt=s\big(\alpha(s)+\beta(s)\ln(1/s)\big),\\
\alpha(s)=\sum_{n\ge0}\Big(\frac{B_n}{n+1}+\frac{A_n}{(n+1)^2}\Big)s^n,\qquad \beta(s)=\sum_{n\ge0}\frac{A_n}{n+1}s^n.
\end{gathered}
\end{equation}
The coefficients of \(\alpha\) and \(\beta\) are bounded in modulus by \(|A_n|+|B_n|\), so both series converge on \(|s|<s_0\). They are real on the real axis because \(A_n,B_n\) are real, and \(n=0\) gives \(\alpha(0)=A_0+B_0\) and \(\beta(0)=A_0\). On \((0,s_1)\) the function \(\delta\) is real-analytic since \(\tau\) is, and \(\delta'=\tau>0\) with \(\delta(0^+)=0\). With \(\delta_1=\delta(s_1)\) the inverse of \(\delta\) is a map \(\sigma:(0,\delta_1)\to(0,s_1)\). By the real-analytic inverse function theorem \(\sigma\) is real-analytic, so \(G=f\circ\sigma\) is real-analytic on \((0,\delta_1)\).

\paragraph{Reduction to a function that vanishes at \(s=0\).} We prove that the function \(G\) is D-finite on no nonempty open subinterval of \((0,\delta_1)\). If \(G\) were D-finite on such a subinterval, continuation (Section~S2) would make it D-finite on \((0,\delta_1)\). By closure under sums, so is \(G-f(0)=(f-f(0))\circ\sigma\). Replacing \(f\) by \(f-f(0)\) we may assume \(f(0)=0\). As \(f\) is not constant, \(f(s)=f_qs^q+s^{q+1}\tilde f(s)\) with an integer \(q\ge1\), \(f_q\ne0\) and \(\tilde f\in\mathcal O\). An operator \(L\) that annihilates \(G\) turns \(LG=0\) into the vanishing of one function \(Z\in\mathcal R\) of \(s\), and we show that the leading term of \(Z\) is nonzero.

\paragraph{The scaling derivative in the variable \(s\).} The rules of Section~S3 work in the variable \(s\), so the scaling derivative in \(\delta\) has to be written as an operator on functions of \(s\). We set \(\rho=\delta(s)/(s\,\tau(s))=(\alpha+\beta\Lambda)/D\), so that \(\rho\in\mathcal R\), and define \(\Theta=\rho\,\theta_s\). The operator \(\Theta\) maps \(\mathcal R\) into \(\mathcal R\), and it is the scaling derivative in \(\delta\) written in the variable \(s\). For \(h\in C^1(0,s_1)\) the chain rule gives, at \(\delta\in(0,\delta_1)\) and \(s=\sigma(\delta)\),
\begin{equation}\label{eq:chain}
\delta\frac{d}{d\delta}\big(h\circ\sigma\big)(\delta)=\delta(s)\,h'(s)\,\sigma'(\delta)=\frac{\delta(s)}{\tau(s)}h'(s)=\big(\Theta h\big)(s).
\end{equation}
By induction \(\theta_\delta^{\,j}(h\circ\sigma)=(\Theta^jh)\circ\sigma\) for \(h\in\mathcal R\) and \(j\ge0\), where \(\theta_\delta=\delta\,d/d\delta\). Also \(\delta^a\cdot(h\circ\sigma)=\big(\delta(\cdot)^ah\big)\circ\sigma\), where \(\delta(\cdot)^a\) denotes the function \(s\mapsto\delta(s)^a\).

\paragraph{The operator in Euler form.} We suppose that \(L=\sum_{k=0}^np_k(\delta)\,d^k/d\delta^k\) with \(p_n\ne0\) annihilates \(G\) on \((0,\delta_1)\). The rules of Section~S3 handle polynomials in a scaling derivative, so we bring \(L\) into Euler form. Induction on \(k\) gives \(\delta^k\,d^k/d\delta^k=[\theta_\delta]_k\), where \([z]_k=z(z-1)\cdots(z-k+1)\) and \([z]_0=1\). The induction step uses \(\theta_\delta\big(\delta^kh^{(k)}\big)=k\,\delta^kh^{(k)}+\delta^{k+1}h^{(k+1)}\). We expand \(p_k(\delta)\,\delta^{n-k}=\sum_{a=0}^{a_1}\gamma_{k,a}\delta^a\), where \(a_1\) is the largest power of \(\delta\) that occurs, and set \(P_a(z)=\sum_{k=0}^n\gamma_{k,a}[z]_k\). The operator then takes the Euler form
\begin{equation}\label{eq:euler}
\delta^nL=\sum_{a=0}^{a_1}\delta^aP_a(\theta_\delta).
\end{equation}
The polynomial \(p_n\) has a nonzero coefficient \(\gamma_{n,a^*}\), so \(P_{a^*}\) has degree \(n\) and the \(P_a\) are not all zero. The lowest power with a nonzero polynomial is \(a_0=\min\{a:P_a\ne0\}\). By (\ref{eq:chain}) we find
\begin{equation}
0=\delta^nLG=\Big(\sum_{a=a_0}^{a_1}\delta(\cdot)^a\,P_a(\Theta)f\Big)\circ\sigma,
\end{equation}
so the function \(Z=\sum_{a=a_0}^{a_1}\delta(\cdot)^aP_a(\Theta)f\in\mathcal R\) vanishes identically on \((0,s_1)\).

\paragraph{The leading term of \(Z\).} The contradiction comes from the leading term of \(Z\), which we assemble from those of \(f\), \(\rho\) and \(\delta\). The leading term of \(f\) is \(f\equiv f_qs^q\pmod{F^{q+1}}\), since \(s^{q+1}\tilde f\in F^{q+1}\). The leading term of \(\rho\) is \(\rho\equiv1+w^{-1}\pmod{F^1}\). We write \(\alpha_0=\alpha(0)\) and \(\beta_0=\beta(0)\). The congruence follows from \((\alpha_0+\beta_0\Lambda)/D_0=(A_0+B_0+A_0\Lambda)/(B_0+A_0\Lambda)=1+w^{-1}\) and from
\begin{equation}
\rho-\frac{\alpha_0+\beta_0\Lambda}{D_0}=\frac{\big((\alpha-\alpha_0)+(\beta-\beta_0)\Lambda\big)D_0-(\alpha_0+\beta_0\Lambda)\big((B-B_0)+(A-A_0)\Lambda\big)}{D\,D_0}.
\end{equation}
The four differences \(\alpha-\alpha_0\), \(\beta-\beta_0\), \(A-A_0\) and \(B-B_0\) are each \(s\) times an element of \(\mathcal O\). The numerator is thus \(s\) times an element of \(\mathcal P\), and the difference lies in \(F^1\).

We take \(X\equiv s^q\varphi\pmod{F^{q+1}}\) with \(\varphi\in\mathbb K\). Then (\ref{eq:thetas}) gives \(\theta_sX\equiv s^q(q\varphi-\varphi')\), and (\ref{eq:mult}) with \(\rho\equiv s^0(1+w^{-1})\pmod{F^1}\) gives
\begin{equation}
\Theta X\equiv s^q\,T_q\varphi\pmod{F^{q+1}} .
\end{equation}
By induction on \(j\), \(\Theta^jf\equiv f_qs^q\,T_q^j1\pmod{F^{q+1}}\), and by linearity \(P(\Theta)f\equiv f_qs^q\,P(T_q)1\pmod{F^{q+1}}\) for every \(P\in\mathbb C[z]\).

From (\ref{eq:delta}), \(\delta(s)=s(\alpha+\beta\Lambda)\equiv s(\alpha_0+\beta_0\Lambda)=s\,A_0(w+1)\pmod{F^2}\), since the difference is \(s\big((\alpha-\alpha_0)+(\beta-\beta_0)\Lambda\big)\in F^2\). Repeated use of (\ref{eq:mult}) gives \(\delta^a\equiv s^aA_0^a(w+1)^a\pmod{F^{a+1}}\) for \(a\ge0\), and then
\begin{equation}
\delta^aP_a(\Theta)f\equiv f_qA_0^a\,s^{a+q}(w+1)^aP_a(T_q)1\pmod{F^{a+q+1}} .
\end{equation}
Only the term with \(a=a_0\) contributes to the leading term of \(Z\). For \(a>a_0\) the term \(\delta^aP_a(\Theta)f\) lies in \(F^{a+q}\subset F^{a_0+q+1}\). The membership follows from \(f\in F^q\) and \(\delta=s(\alpha+\beta\Lambda)\in F^1\). It also uses \(\Theta F^q\subset F^q\), which holds by (\ref{eq:filt}) and \(\rho\in\mathcal R\). Summing over \(a\), we obtain
\begin{equation}
Z\equiv s^{a_0+q}\,\varphi_*\pmod{F^{a_0+q+1}},\qquad \varphi_*=f_qA_0^{a_0}(w+1)^{a_0}P_{a_0}(T_q)1 .
\end{equation}

\paragraph{The contradiction.} Here \(f_q\ne0\) and \(A_0\ne0\). In \(\mathbb K\) we have \((w+1)^{a_0}\ne0\), and \(P_{a_0}(T_q)1\ne0\) by (\ref{eq:PT}). As \(\mathbb K\) is an integral domain, \(\varphi_*\ne0\). We conclude from (\ref{eq:lead}) that \(Z(s)\ne0\) for all sufficiently small \(s>0\). This contradicts \(Z\equiv0\) on \((0,s_1)\).

\section{The top}\label{sec:top}

The action of the top near the separatrix has the form of Section~S4, and we take \(\mu=1-m(y)\) in the role of \(s\). The variable \(\mu\) measures the distance from the separatrix in the elliptic parameter, and it is proportional to \(1-y\) near the separatrix.

\paragraph{From the energy to the elliptic parameter.} The energy enters Section~S4 as a holomorphic function \(f\) of the small variable, so we express \(y\) through \(\mu\). The identity \(\kappa-y-y(\kappa-1)=\kappa(1-y)\) gives \(\mu=\kappa(1-y)/(\kappa-y)\). Its derivative is \(d\mu/dy=\kappa\big(-(\kappa-y)+(1-y)\big)/(\kappa-y)^2=-\kappa(\kappa-1)/(\kappa-y)^2<0\), and \(\mu(0)=1\), \(\mu(1)=0\). The map \(y\mapsto\mu\) is thus a decreasing real-analytic bijection \((0,1)\to(0,1)\). With \(\bar y=1-y\) the relation \(\mu(\kappa-1+\bar y)=\kappa\bar y\) gives \(\bar y(\kappa-\mu)=(\kappa-1)\mu\), and then \(\kappa-y=\kappa-1+\bar y=(\kappa-1)\kappa/(\kappa-\mu)\). We differentiate \(\bar y=(\kappa-1)\mu/(\kappa-\mu)\) with respect to \(\mu\) and obtain \(-dy/d\mu=(\kappa-1)\big((\kappa-\mu)+\mu\big)/(\kappa-\mu)^2\). Together these give
\begin{equation}\label{eq:mu}
1-y=\frac{(\kappa-1)\mu}{\kappa-\mu},\qquad 1-\frac y\kappa=\frac{\kappa-1}{\kappa-\mu},\qquad \frac{dy}{d\mu}=-\frac{\kappa(\kappa-1)}{(\kappa-\mu)^2}.
\end{equation}

\paragraph{The gap in action.} The distance \(\delta\) of Section~S4 is the gap \(I_s-I(y)\) between the action of the separatrix and the action of the orbit. We write it as an integral over \(\mu\). By (\ref{eq:mu}), \(u(y)=\frac1{\pi\sqrt\kappa}\big((\kappa-\mu)/(\kappa-1)\big)^{1/2}\mathsf K(1-\mu)\). With the substitution \(y'=y(t)\) we obtain
\begin{equation}
\begin{split}
\int_y^{1}u(y')\,dy'&=\int_0^\mu\frac{1}{\pi\sqrt\kappa}\Big(\frac{\kappa-t}{\kappa-1}\Big)^{1/2}\mathsf K(1-t)\frac{\kappa(\kappa-1)}{(\kappa-t)^2}\,dt\\
&=\frac{\sqrt{\kappa(\kappa-1)}}{\pi}\int_0^\mu \mathsf K(1-t)(\kappa-t)^{-3/2}\,dt .
\end{split}
\end{equation}
We make the substitution first over \((y,1-\epsilon)\) and take the limit \(\epsilon\to0^+\) by monotone convergence, since the integrand is positive. With \((\kappa-t)^{-3/2}=\kappa^{-3/2}(1-t/\kappa)^{-3/2}\) the prefactor becomes \(\sqrt{\kappa-1}/(\pi\kappa)=\sqrt{r(1-r)}/\pi=2c_2\). The gap in action is thus
\begin{equation}\label{eq:gap}
I_s-I(y)=\int_0^{\mu}\tau(t)\,dt,\qquad \tau(t)=2c_2\Big(1-\frac t\kappa\Big)^{-3/2}\mathsf K(1-t),\qquad c_2=\frac{\sqrt{r(1-r)}}{2\pi}.
\end{equation}
The integral is finite by (\ref{eq:delta}) and the splitting of \(\tau\) below. This gives \(I_s=I(y)+\int_0^\mu\tau<\infty\).

\paragraph{The logarithm in the period.} Section~S4 needs \(\tau\) split into a logarithm and a regular part with holomorphic coefficients \(A\) and \(B\). For \(0<|k'|<1\), Eq.~19.12.1 of Ref.~\cite{dlmf19} states \(\mathsf K(k)=\sum_{n\ge0}c_nk'^{2n}\big(\ln(1/k')+d_n\big)\) in the modulus convention, with \(c_n=\big((\tfrac12)_n/n!\big)^2\) and \(d_n=\psi(1+n)-\psi(\tfrac12+n)\). Here \(\psi\) is the digamma function, not the rapidity of the main text. Equation~19.12.3 of Ref.~\cite{dlmf19} gives \(d_0=2\ln2\). In the parameter convention \(\mathsf K(1-t)\) corresponds to \(k'^2=t\), so \(\ln(1/k')=\frac12\ln(1/t)\) and
\begin{equation}\label{eq:Kexp}
\mathsf K(1-t)=\frac12\ln\frac1t\sum_nc_nt^n+\sum_nc_nd_nt^n,\qquad 0<t<1 .
\end{equation}
The series \(\sum c_nt^n={}_2F_1(\tfrac12,\tfrac12;1;t)\) has radius \(1\). Equation 19.12.3 of Ref.~\cite{dlmf19} gives \(d_{n+1}=d_n-2/((2n+1)(2n+2))\), and \(d_n\to0\) because \(\psi(1+n)-\psi(\tfrac12+n)\to0\). So \(d_n\) decreases to \(0\) and \(0<d_n\le d_0\), and the series \(\sum c_nd_nt^n\) has radius at least \(1\). The factor \((1-t/\kappa)^{-3/2}\) is holomorphic on \(|t|<\kappa\). We multiply (\ref{eq:Kexp}) by \(2c_2(1-t/\kappa)^{-3/2}\) and obtain \(\tau(t)=A(t)\ln(1/t)+B(t)\) for \(0<t<1\) with
\begin{equation}\label{eq:AB}
A(t)=c_2\Big(1-\frac t\kappa\Big)^{-3/2}\sum_{n\ge0}c_nt^n,\qquad B(t)=2c_2\Big(1-\frac t\kappa\Big)^{-3/2}\sum_{n\ge0}c_nd_nt^n .
\end{equation}
Both are holomorphic on \(|t|<1\) and real on \((-1,1)\), with \(A(0)=c_2>0\) and \(B(0)=2c_2d_0=4\ln2\cdot c_2=c_2\ln16\).

\paragraph{Conclusion for the top.} We apply Section~S4 with \(s_0=1/2\), the functions \(A,B\) of (\ref{eq:AB}) and \(f(\mu)=1-(\kappa-1)\mu/(\kappa-\mu)\). This \(f\) is holomorphic on \(|\mu|<\kappa\) and not constant. The integral \(\delta\) of Section~S4 is then the gap (\ref{eq:gap}), so \(\delta(\mu)=I_s-I(y)\), and (\ref{eq:mu}) gives \(f(\mu)=y\). With \(\sigma\) the inverse of \(\delta\), the composition of Section~S4 is \(G(\delta)=f(\sigma(\delta))=y(I_s-\delta)\) for \(\delta\in(0,\delta_1)\). By Section~S4 the function \(\delta\mapsto y(I_s-\delta)\) is not D-finite on \((0,\delta_1)\). By reflection (Section~S2) with \(c=I_s\), \(y\) is not D-finite on \((I_s-\delta_1,I_s)\). If \(y\) were D-finite on a nonempty open \(J\subset(0,I_s)\), its annihilator would by continuation annihilate \(y\) on all of \((0,I_s)\) and in particular on \((I_s-\delta_1,I_s)\), which is impossible. The same holds for \(E=\frac b2y\), because a nonzero constant multiple does not change D-finiteness.

\paragraph{Consequences.} Rational coefficients reduce to polynomial ones by clearing denominators, and algebraic coefficients reduce to polynomial ones by Section~S2. We take an inhomogeneous equation \(Ly=h\) with \(L_h h=0\), where \(L\) and \(L_h\) are nonzero operators with polynomial coefficients. Then \((L_h\circ L)y=0\). Here \(L_h\circ L\ne0\) because its leading coefficient is the product of the leading coefficients of \(L_h\) and \(L\). Finally, \(y(I)\) has no representation \(\sum_{i=1}^N A_i(I)\,\Phi_i(g_i(I))\) on any nonempty open \(J\subset(0,I_s)\). Here \(A_i\) and \(g_i\) are algebraic functions in \(\mathcal A(J)\). Each \(\Phi_i\) is holomorphic on an open set \(U_i\supset g_i(J)\) and annihilated there by a nonzero linear differential operator with polynomial coefficients. Each term would be D-finite on \(J\) by algebraic substitution, and so would their sum, which equals \(y\). The Heun equation and its confluent forms are linear with polynomial coefficients, and the same holds for the Gauss and the generalized hypergeometric equations. Every solution of these equations, composed with an algebraic argument and multiplied by an algebraic prefactor, is thus excluded. The Hannay angle \(\Delta\Theta=-\pi\big(1+E''(I)/\omega\big)\) of Eq.~(5) of the main text is not D-finite on \(J\) either. Otherwise \(E''\) would be D-finite by closure under sums, and an operator \(L\ne0\) with \(LE''=0\) would give \((L\circ d^2/dI^2)E=0\).

\section{The pendulum and a direct search for a recurrence}\label{sec:pendulum}

The pendulum has the same logarithmic period at its separatrix, so the argument is not specific to the top. We take \(H=p^2/2-\omega_0^2\cos\theta\) with librations \(E\in(-\omega_0^2,\omega_0^2)\), \(k^2=(E+\omega_0^2)/(2\omega_0^2)\) and \(\mu=1-k^2\). The action and its derivative are
\begin{equation}
I(E)=\frac{8\omega_0}{\pi}\big[\mathsf E(k^2)-(1-k^2)\mathsf K(k^2)\big],\qquad \frac{dI}{dE}=\frac{T(E)}{2\pi}=\frac{2\mathsf K(k^2)}{\pi\omega_0},
\end{equation}
with \(I_s=8\omega_0/\pi\). Here \(\mathsf E\) is the complete elliptic integral of the second kind and \(T(E)\) is the period. The action vanishes at \(k=0\), and its derivative follows from \(d[\mathsf E(m)-(1-m)\mathsf K(m)]/dm=\mathsf K(m)/2\) and \(dk^2/dE=1/(2\omega_0^2)\). Since \(E=\omega_0^2(1-2\mu)\), the gap in action is
\begin{equation}
I_s-I=\int_0^\mu\tau(t)\,dt,\qquad \tau(t)=\frac{4\omega_0}{\pi}\mathsf K(1-t)=A(t)\ln\frac1t+B(t),
\end{equation}
with \(A(t)=\frac{2\omega_0}\pi\sum c_nt^n\) and \(B(t)=\frac{4\omega_0}\pi\sum c_nd_nt^n\) by (\ref{eq:Kexp}). So \(A(0)=2\omega_0/\pi>0\) and \(\hat b=B(0)/A(0)=\ln16\). Applying Section~S4 with \(f(\mu)=\omega_0^2(1-2\mu)\) and the argument of Section~S5, we find that \(E(I)\) is not D-finite on any nonempty open subinterval of \((0,8\omega_0/\pi)\).

A direct search supports Theorem~1 of the main text. A function analytic at \(I=0\) is D-finite if and only if its Taylor coefficients satisfy a linear recurrence with polynomial coefficients. We computed the first 420 Taylor coefficients of \(E(I)\) at \(I=0\) in exact arithmetic for \(\kappa=4\) and \(9/4\) and for the pendulum. We tested every recurrence of order 1 to 15 and degree at most 59 for which the 420 coefficients give at least 15 more equations than unknowns. These trial recurrences have at most 399 unknown coefficients, and none of them holds. The same search finds the recurrence of the inverse function \(I(E)\) at once. It has order 2 and degree 3 for the top and order 1 and degree 2 for the pendulum. We compute the ranks modulo the prime \(2^{61}-1\). Full rank modulo this prime implies full rank over \(\mathbb Q\) because the script checks that the prime divides no denominator. The scripts are available at \url{https://doi.org/10.5281/zenodo.24641073}.

\section{Separatrices through nondegenerate saddles}\label{sec:saddle}

The period has the logarithmic form of Section~S4 whenever the Hamiltonian is real-analytic and the separatrix passes only through nondegenerate saddles. The logarithm is the time that the orbit spends near each saddle, where the motion is that of an inverted oscillator. Lemma~7.2 of Ref.~\cite{neishtadt2025} proves this form for the orbits outside a figure-eight separatrix, and we extend its argument to a separatrix through several saddles.

We take a real-analytic Hamiltonian \(H\) with one degree of freedom on a surface with a real-analytic area form. Let \(E_s\) be the energy of the separatrix and \(\Gamma\) a compact connected component of the level set \(H=E_s\) on which every equilibrium is a nondegenerate saddle. We consider a family of periodic orbits on one side of \(\Gamma\) that converge to a closed curve in \(\Gamma\) as their energy tends to \(E_s\). This curve consists of saddles and of arcs of \(\Gamma\) that connect them. We write \(\varepsilon=E-E_s\) for the energy measured from the separatrix, which has one sign on the family. In each period the orbit passes saddle \(j\) of the curve \(n_j\ge1\) times.

\paragraph{Passage by a saddle.} The time of one passage is the time that an inverted oscillator needs to cross a fixed square. Near saddle \(j\) there are real-analytic canonical coordinates \((\xi,\eta)\) in which
\begin{equation}\label{eq:nf}
H=E_s+h_j(\xi\eta),\qquad h_j(0)=0,\qquad h_j'(0)=\lambda_j>0 .
\end{equation}
Here \(h_j\) is real-analytic and \(\lambda_j\) is the Lyapunov exponent of the saddle. Equation~(\ref{eq:nf}) is the Birkhoff normal form of \(H\) at the saddle. In linear canonical coordinates the quadratic part of \(H-E_s\) is \(\lambda_j\xi\eta\), and a Hamiltonian in normal form Poisson-commutes with this quadratic part, so it is a function of \(\xi\eta\). Theorem~1.1 of Ref.~\cite{zung2005} states that the normalizing transformation converges for every real-analytic integrable Hamiltonian. A Hamiltonian with one degree of freedom is integrable because \(H\) is its own integral.

The product \(\zeta=\xi\eta\) is conserved, and Hamilton's equations are \(\dot\xi=h_j'(\zeta)\xi\) and \(\dot\eta=-h_j'(\zeta)\eta\). We choose \(\varrho>0\) such that the coordinates cover the square \(|\xi|,|\eta|\le\varrho\) and \(h_j'>0\) for \(|\zeta|\le\varrho^2\). An orbit with \(0<|\zeta|<\varrho^2\) enters the square on a side \(|\eta|=\varrho\), where \(|\xi|=|\zeta|/\varrho\). As \(|\xi|\) grows in proportion to \(e^{h_j'(\zeta)t}\), the orbit leaves on a side \(|\xi|=\varrho\) after the time
\begin{equation}\label{eq:pass}
t_j=\frac{1}{h_j'(\zeta)}\ln\frac{\varrho^2}{|\zeta|} .
\end{equation}
The energy fixes the product \(\zeta\). As \(h_j'(0)\ne0\), the function \(h_j\) has a real-analytic inverse \(\zeta_j\) near \(0\) with \(\zeta_j(0)=0\) and \(\zeta_j'(0)=1/\lambda_j\). On the orbit of energy \(E_s+\varepsilon\) we thus have \(\zeta=\zeta_j(\varepsilon)\) and \(1/h_j'(\zeta)=\zeta_j'(\varepsilon)\). The quotient \(\zeta_j(\varepsilon)/\varepsilon\) is real-analytic near \(0\) and equals \(1/\lambda_j>0\) at \(\varepsilon=0\). For small \(\varepsilon\ne0\) it is positive, so \(|\zeta|=|\varepsilon|\,\zeta_j(\varepsilon)/\varepsilon\). Equation~(\ref{eq:pass}) becomes
\begin{equation}\label{eq:passlog}
t_j=\zeta_j'(\varepsilon)\ln\frac1{|\varepsilon|}+\zeta_j'(\varepsilon)\ln\frac{\varrho^2\varepsilon}{\zeta_j(\varepsilon)} ,
\end{equation}
and the second term is real-analytic at \(\varepsilon=0\).

\paragraph{Motion between the saddles.} The orbit needs a finite time from one square to the next, and this time is analytic in the energy. On an exit side \(\xi=\pm\varrho\) the energy is \(E_s+h_j(\pm\varrho\eta)\), and its derivative with respect to \(\eta\) is \(\pm\varrho h_j'\ne0\). The difference \(\varepsilon\) is thus a real-analytic coordinate on each exit side, and by the same argument on each entry side. The flow crosses these sides transversally because \(\dot\xi\ne0\) on \(|\xi|=\varrho\) and \(\dot\eta\ne0\) on \(|\eta|=\varrho\). After it leaves a square the orbit follows an arc of \(\Gamma\) to the next square, and on this arc the Hamiltonian vector field does not vanish. The solution of an analytic differential equation is analytic in its initial point and in the time. By the implicit function theorem the time at which it reaches a transverse analytic segment is an analytic function of the initial point. The transit time from an exit side to the next entry side is thus real-analytic in \(\varepsilon\) on a neighborhood of \(\varepsilon=0\). At \(\varepsilon=0\) it is the finite transit time along the arc of \(\Gamma\).

\paragraph{The period.} One period consists of the passages by the saddles and of the transits between them. We add the times (\ref{eq:passlog}) and the transit times and obtain
\begin{equation}\label{eq:Tsaddle}
T(\varepsilon)=A_\Gamma(\varepsilon)\ln\frac1{|\varepsilon|}+B_\Gamma(\varepsilon),\qquad A_\Gamma(\varepsilon)=\sum_jn_j\,\zeta_j'(\varepsilon),\qquad A_\Gamma(0)=\sum_j\frac{n_j}{\lambda_j}>0 ,
\end{equation}
where \(B_\Gamma\) is real-analytic at \(\varepsilon=0\). The coefficient of the logarithm at the separatrix is the sum of the inverse Lyapunov exponents of the saddles, counted with the number of passages. The action \(I\) of the orbit satisfies \(dI/dE=T/2\pi\). We set \(s=|\varepsilon|\) and write \(\delta(s)\) for the integral of \(T/2\pi\) from \(0\) to \(s\). This integral is the distance in action from the separatrix, and it is finite by (\ref{eq:intlog}). Then \(d\delta/ds=A(s)\ln(1/s)+B(s)\) with \(A(s)=A_\Gamma(\pm s)/2\pi\) and \(B(s)=B_\Gamma(\pm s)/2\pi\), where the sign is that of \(\varepsilon\) on the family. Both functions extend holomorphically to a disk \(|s|<s_0\), they are real on \((-s_0,s_0)\), and \(A(0)>0\). The energy is \(f(s)=E_s\pm s\), which is not constant. The hypothesis of Theorem~2 of the main text thus holds. By Section~S4 the energy is not a D-finite function of the action on any interval of actions sufficiently close to the separatrix.

\paragraph{The anharmonicity.} The frequency of the orbit depends more and more steeply on the action as the orbit approaches the separatrix, and (\ref{eq:Tsaddle}) fixes the law. We write \(\tau=d\delta/ds=A(s)\Lambda+B(s)\) with \(\Lambda=\ln(1/s)\) as in (\ref{eq:Lambda}). The energy is \(E=E_s\pm s\), where the upper sign holds for a family above the separatrix energy. The action increases with the energy, so \(I=I_s\pm\delta\) with the action \(I_s\) of the separatrix. Thus \(dI=\pm\tau\,ds\) and \(dE/dI=1/\tau\), which is the frequency of the orbit. A second derivative gives the anharmonicity
\begin{equation}\label{eq:Epp}
E''(I)=\pm\frac1\tau\frac{d}{ds}\Big(\frac1\tau\Big)=\mp\frac{\tau'(s)}{\tau^3}.
\end{equation}
We need four limits for \(s\to0^+\). The derivative of \(\tau\) gives \(-s\tau'(s)=A-sA'\Lambda-sB'\), which tends to \(A(0)\) because \(s\Lambda\to0\). The quotient \(\tau/\Lambda=A+B/\Lambda\) tends to \(A(0)\). By (\ref{eq:delta}) we have \(\delta/(s\Lambda)=\beta+\alpha/\Lambda\), which tends to \(\beta(0)=A(0)\). The same equation gives \(\ln(1/\delta)=\Lambda-\ln(\alpha+\beta\Lambda)\), so \(\ln(1/\delta)/\Lambda\) tends to \(1\). With (\ref{eq:Epp}) we obtain
\begin{equation}\label{eq:Epplim}
E''(I)\,\delta\ln^2\frac1\delta=\pm\big(-s\tau'\big)\,\frac{\delta}{s\Lambda}\,\Big(\frac{\ln(1/\delta)}{\Lambda}\Big)^{2}\Big(\frac{\Lambda}{\tau}\Big)^{3}\;\longrightarrow\;\pm\frac{1}{A(0)} .
\end{equation}
With \(A(0)=A_\Gamma(0)/2\pi\) the anharmonicity thus diverges as
\begin{equation}\label{eq:anh}
E''(I)\simeq\pm\frac{2\pi}{A_\Gamma(0)\,\delta\ln^2(1/\delta)},\qquad A_\Gamma(0)=\sum_j\frac{n_j}{\lambda_j} .
\end{equation}
The main text writes \(t_s\) for the time \(A_\Gamma(0)\). The factor \(\ln(1/\delta)/\Lambda\) differs from \(1\) by a term of order \(\ln\Lambda/\Lambda\), so the approach to (\ref{eq:anh}) is logarithmically slow. For the librations of the pendulum the left-hand side of (\ref{eq:Epplim}) times \(A(0)\) is \(-0.46\), \(-0.78\) and \(-0.98\) at \(s=10^{-5}\), \(10^{-20}\) and \(10^{-300}\). For the top the lower sign holds and \(A_\Gamma(0)=2/(b\sqrt{\kappa-1})\), so \(E''\simeq-\pi b\sqrt{\kappa-1}/[\delta\ln^2(1/\delta)]\). With \(\Delta\Theta=-\pi(1+E''/\omega)\) and \(\omega=b\sqrt\kappa\) this is Eq.~(12) of the main text at leading order.

\paragraph{The top and the pendulum.} Both examples of Sections~S5 and S6 agree with (\ref{eq:Tsaddle}). An orbit of the top about the \(S_y\) axis passes each of the two saddles \(\pm S_z\) once in a period. Both saddles have \(\lambda=b\sqrt{\kappa-1}\), so (\ref{eq:Tsaddle}) gives \(A(0)=1/(\pi b\sqrt{\kappa-1})\) in the variable \(s=E_s-E\) with \(E_s=b/2\). Section~S5 gives \(A(0)=c_2\) in the variable \(\mu\) by (\ref{eq:AB}). With \(1-y=2s/b\) the relation (\ref{eq:mu}) gives \(d\mu/ds=2\kappa/[b(\kappa-1)]\) at the separatrix, and \(c_2\,d\mu/ds=1/(\pi b\sqrt{\kappa-1})\). A libration of the pendulum passes its saddle twice in a period and \(\lambda=\omega_0\), so (\ref{eq:Tsaddle}) gives \(A(0)=1/(\pi\omega_0)\). Section~S6 gives \(A(0)=2\omega_0/\pi\) in the variable \(\mu\) with \(s=2\omega_0^2\mu\), which is the same value. We also integrated the equations of motion of the top for \(\kappa=2.6\) and \(\kappa=4\). Between \(s=10^{-5}\) and \(s=10^{-7}\) the period grows as \((2/\lambda)\ln(1/s)\) to a relative accuracy better than \(10^{-5}\).

\section{Formal verification}\label{sec:lean}

We formalized the argument of Sections~S2 to S6 in the proof assistant Lean~4 with its mathematical library Mathlib, both at version 4.29.0. The source is provided as supplementary data (HannayLean.zip) and at \url{https://github.com/dubussygauss-lab/HannayLean}. It compiles with no unproved step. Every theorem in it depends only on the three standard axioms of Lean, namely \texttt{propext}, \texttt{Classical.choice} and \texttt{Quot.sound}.

The formal development contains the leading term (S15) of \(P(T_q)1\) and the Euler form (S20). It contains the closure properties of Section~S2 that the proof uses and the leading-term rules of Section~S3. It also contains the integral (S17), the construction (S18) and the general theorem of Section~S4, which is Theorem~2 of the main text and needs no hypothesis. On this basis it proves the first statement of Theorem~1 of the main text for the top, the same statement for the pendulum of Section~S6, and the extension to rational coefficients and to D-finite right-hand sides of Section~S5. The same files check the identity \(\langle S_y\rangle=\nu/\omega\) of Eqs.~(3) and (4) of the main text and the series inversion of Appendix~E.1.

Mathlib contains no complete elliptic integrals. We thus define \(\mathsf K\) by its integral and take the expansion (\ref{eq:Kexp}) as an explicit hypothesis of the theorems on the top and the pendulum. The formal proof of Theorem~1 applies the general theorem on the whole range \(0<\mu<1\), so it needs no analyticity of \(\mathsf K\) beyond (\ref{eq:Kexp}). The formalization omits the closure under algebraic substitution used in Section~S5 and with it the second statement of Theorem~1. It also omits the closed form of the pendulum action, the numerical search and Section~S7.

\bibliographystyle{unsrtnat}
\bibliography{refs}